%% file: main_arxiv.tex
\pdfoutput=1 
\documentclass[sigconf,nonacm]{acmart}
\AtBeginDocument{%
  }

\usepackage{multirow}
\usepackage{enumitem}

\usepackage{amsmath}
\usepackage{bm}
\usepackage{booktabs}
\usepackage{float} 
\usepackage{algorithm}
\usepackage{algpseudocode}
\usepackage{cleveref}

\newcommand{\Kspace}{\mathcal{K}}
\newcommand{\Yspace}{\mathcal{Y}}
\newcommand{\Zspace}{\mathcal{Z}}
\newcommand{\Kmask}{\bm{m}}  
\newcommand{\ztarget}{\bm{z}_{\mathrm{target}}}
\newcommand{\loss}{\mathcal{L}}
\newcommand{\reg}{\mathcal{R}}
\newcommand{\forward}{\mathcal{P}}
\newcommand{\propmap}{g}

\newcommand{\maskbits}{\bm{x}}
\newcommand{\tagvec}{\bm{c}}
\newcommand{\zerone}{\{0,1\}}
\newcommand{\pmspace}{\{-1,+1\}}
\newcommand{\Tag}{\operatorname{Tag}}
\newcommand{\otag}[1]{\ifmmode\mathrm{#1}\else\textup{#1}\fi}
\newcommand{\rate}{\mathrm{rate}}

\AtBeginDocument{%
  \setlength{\abovedisplayskip}{3pt plus 1pt minus 1pt}%
  \setlength{\belowdisplayskip}{3pt plus 1pt minus 1pt}%
  \setlength{\abovedisplayshortskip}{1pt plus 1pt}%
  \setlength{\belowdisplayshortskip}{2pt plus 1pt minus 1pt}%
  \setlength{\textfloatsep}{6pt plus 2pt minus 2pt}%
  \setlength{\floatsep}{6pt plus 2pt minus 2pt}%
  \setlength{\intextsep}{6pt plus 2pt minus 2pt}%
  \setlength{\dbltextfloatsep}{6pt plus 2pt minus 2pt}%
}
\setlist{topsep=2pt,itemsep=1pt,parsep=0pt}

\begin{document}

\title[Machine-Learning Assisted DOE Benchmark]{Physics-Labeled Dataset and Benchmark for Diffractive Optical Element Mask Design}

\author{Leiyu Chao}
\affiliation{%
  \institution{Shanghai Innovation Institute and Shanghai Jiao Tong University}
  \country{China}
}
\email{leiyuchao@sjtu.edu.cn}

\author{Xiantao Cheng}
\affiliation{%
  \institution{Shanghai Jiao Tong University}
  \country{China}
}
\email{chengxiantao@sjtu.edu.cn}

\author{Shan Wu}
\affiliation{%
  \institution{Hefei University of Technology}
  \country{China}
}
\email{wus@hfut.edu.cn}

\author{Yikang Li}
\affiliation{%
  \institution{Shanghai Innovation Institute}
  \country{China}
}
\email{lyk@sii.edu.cn}

\author{Suming Weng}
\affiliation{%
  \institution{Shanghai Jiao Tong University}
  \country{China}
}
\email{wengsuming@sjtu.edu.cn}

\author{Junwei Su}
\affiliation{%
  \institution{University of Science and Technology of China}
  \country{China}
}
\email{junweisu.cs@gmail.com}

\renewcommand{\shortauthors}{Chao et al.}

\begin{abstract}
\input{sections/abstract}
\end{abstract}

\maketitle

\raggedbottom

\input{sections/introduction}

\input{sections/problem_formulation}
\input{sections/method}

\input{sections/experiments}
\input{sections/related_work}
\input{sections/conclusion}

\bibliographystyle{ACM-Reference-Format}
\bibliography{references}
\appendix
\input{appendix/appendix-related-work}
\input{appendix/appendix}

\end{document}

%% file: sections/abstract.tex
Diffractive optical element (DOE) inverse design seeks binary masks that produce
desired optical responses, but the large discrete design space, costly physics
simulations, and inconsistent evaluation protocols hinder fair comparison. We
introduce a physics-labeled dataset and benchmark for target-conditioned binary
DOE mask generation. A shared angular-spectrum propagation oracle assigns six
calibrated optical tags---\otag{peak}, \otag{dark}, \otag{ring},
\otag{focus}, \otag{bright}, and \otag{uniform}---and verifies every proposed
design. The benchmark compares random and genetic search with conditional VAEs,
GANs, discrete diffusion, and discrete flow matching using verified recall,
first-hit oracle calls, threshold robustness, and diversity. Experiments show
that learned generators require substantially fewer oracle evaluations than
search methods; although this call-efficiency gap is broadly stable across
simulation resolutions, its practical value grows as each simulation becomes
more expensive. The advantage also increases as solution density decreases,
indicating that target rarity, rather than mask dimension alone, governs
generation difficulty. Soft-versus-hard held-out splits further show that
generalization depends strongly on prior exposure to physically satisfying
structures, and that no model family dominates across all regimes. We release
the datasets, physics oracle, splits, baselines, and evaluation code at
\url{https://github.com/chaoleiyv/doe_mask_bench}.

%% file: sections/introduction.tex
\section{Introduction}

Diffractive optical elements (DOEs) are thin, patterned structures that control
how light propagates and interferes. Unlike conventional lenses, which rely
mainly on curved surfaces, DOEs use spatial patterns that modify the phase or
amplitude of an incoming wave. They support a wide range of functions,
including focusing, beam shaping, spectral filtering, wavelength separation,
and optical-field engineering
\cite{gerchberg1972practical,lee1979binary,kazanskiy2026wavelength}.
Their planar form also makes them suitable for lithographic fabrication and
integration with compact photonic systems
\cite{piggott2015inverse,su2018fully}.

Designing a DOE requires solving an inverse problem. In the forward problem, a
known device is simulated to determine the optical response it produces. In
inverse design, the desired response is specified first, and the goal is to find
a device that produces it. This is challenging because even a binary DOE can
have an enormous number of possible configurations, and each candidate is
typically evaluated using an expensive wave-propagation simulation.
Super-oscillatory focusing is one important application
\cite{chen2019superoscillation}, but the broader problem is to efficiently find
binary masks that satisfy one or more desired optical properties.

A DOE can be described by controllable design units such as rings, pixels, or
meta-atoms. It is typically represented by a binary vector where each entry selects one of two optical states. In our benchmark, each entry controls one concentric ring. A forward physical process
$\forward$ maps the mask to a propagated optical field or intensity
distribution, from which properties such as central brightness, ring structure,
energy concentration, contrast, and uniformity are measured. Because many
different masks can produce the same desired behavior, the goal is not to
recover a unique ground-truth design, but to find \emph{any} mask that is
verified by physics to satisfy the target.

\paragraph{A Physics-Labeled Benchmark for DOE Design.}
A major limitation of current DOE research is the lack of a common evaluation
framework. Different studies often use different simulators, physical
parameters, datasets, objectives, success criteria, and computational budgets.
This makes direct comparison difficult: an apparent improvement may reflect a
better algorithm, but it may also result from an easier target or evaluation
setting.

Traditional methods, including evolutionary algorithms, particle swarm
optimization, and direct binary search, operate naturally on discrete masks
\cite{seldowitz1987synthesis}. However, they typically evaluate many candidates,
so their cost grows directly with the number of physics simulations. Machine
learning offers a complementary strategy: a model first learns from a large
collection of simulated masks and is then reused to propose designs for new
targets. Relevant approaches include conditional variational autoencoders,
generative adversarial networks, diffusion models, and flow-based models
\cite{kingma2014auto,goodfellow2014generative,ma2021deep,liu2021tackling,jiang2021deep,wiecha2021deep}.
Although this approach requires an offline cost for data generation and
training, an accurate model may need only a few new simulations for each design
query.

Scientific design, however, differs from ordinary image generation. A DOE
cannot be accepted because its pattern looks plausible or matches a semantic
description; its optical behavior must be verified by simulation or experiment.
A fair comparison should therefore evaluate the complete
\emph{proposal--verification loop}: a method proposes a mask, a shared physics
simulator verifies it, and the process continues until a valid design is found
or the evaluation budget is exhausted.

Motivated by this need, we introduce a physics-labeled benchmark for
target-conditioned DOE generation. A user specifies one or more desired optical
properties, and a method must propose binary masks that physically satisfy
them. At the center of the benchmark is a shared \emph{physics oracle}: a fixed
angular-spectrum simulator that generates dataset labels and serves as the
final verifier. The oracle summarizes each simulated response using six
representative and calibrated optical tags, describing central and annular beam shapes, energy
concentration, contrast, and smoothness. Their relationships also create a
structured test of conditional generation. For example, \otag{peak} and
\otag{dark} describe opposing center behavior, while \otag{focus} and
\otag{ring} favor different spatial distributions of energy. In contrast,
\otag{peak} and \otag{focus} are often compatible. The \otag{bright} and
\otag{uniform} tags further test whether a model can control global appearance
without losing the requested beam shape. The label space therefore includes
compatible, conflicting, related, and partially independent properties.

Tag thresholds are calibrated separately at each simulation resolution so that
each individual tag occurs at a controlled rate under random masks. This makes
the labels reproducible, relatively rare physical events rather than
hand-selected visual categories.

A design request may contain one tag or a combination, such as
\otag{peak}+\otag{focus}. A candidate is successful when the shared oracle
confirms every requested property; additional unrequested properties are
allowed. All methods are evaluated using the same oracle, targets, and success
rule. The benchmark compares random search, genetic search, conditional VAEs,
conditional GANs, discrete diffusion, and discrete flow matching.

In addition to verified recall, the benchmark records the number of candidates
evaluated before the first valid design is found, which we call the
\emph{first-hit cost}. It also measures distance from the acceptance thresholds,
duplicate generation, and structural diversity. The released artifact includes
the binary-mask datasets, calibrated thresholds, split manifests, physics
oracle, baseline implementations, and training and evaluation code.

\paragraph{Benchmark Scope and Main Findings.}
The benchmark serves two related communities. For optical-design researchers,
it provides a reusable dataset, simulator, and evaluation protocol. For
machine-learning researchers, it provides a controlled generation problem in
which every output must pass an explicit physical test.

We deliberately focus on binary, radially symmetric masks evaluated with a
scalar diffraction model. This controlled setting enables systematic
comparison, but it does not cover all practical DOE problems. General
two-dimensional layouts, continuous objectives, fabrication constraints,
uncertainty, and experimental validation remain important directions for
future extensions.

Rather than seeking a single universally best generator, our experiments
examine when different methods succeed, how much verification they require,
and how well they generalize. The results lead to four main observations.

\begin{itemize}[leftmargin=*]

    \item \textbf{Learned generators substantially reduce repeated physics
    simulations.}
    Once trained, generative models often find valid masks in one or a few
    verification calls, whereas search methods may require hundreds or
    thousands. The relative call-efficiency gap is broadly stable across
    simulation resolutions, but its practical importance grows because each
    high-resolution simulation is more expensive. The advantage also increases as valid masks become rarer. This effect
    appears both when the design space is enlarged under fixed criteria and when
    the criteria are tightened at a fixed dimension. Interestingly, our empirical study shows that the key variable is
    \emph{solution density}---the fraction of masks that satisfy the
    target---rather than design dimension alone.

    \item \textbf{Physical exposure matters more than label exposure alone.}
    We introduce two forms of held-out target combinations. For a
    \emph{soft held-out} target, the joint label is removed, but masks that
    physically possess both properties may remain under single-tag labels. For
    a \emph{hard excluded} target, all satisfying masks are removed from the
    training corpus. Every tested generator performs substantially better on
    soft targets, showing that apparent compositional generalization often
    depends on prior exposure to the underlying physical structures.

    \item \textbf{No model family dominates in every regime.}
    Conditional GANs and VAEs are comparatively robust on physically unseen
    property combinations. Diffusion and flow models are competitive on
    training-supported targets and produce highly diverse masks, but can
    degrade sharply on unseen combinations. Performance therefore depends on
    both the generative objective and the representation of target conditions.

    \item \textbf{Image-generation settings do not automatically transfer to
    physics-based design.}
    Diffusion and flow models perform best with moderate classifier-free
    guidance. Stronger guidance, although common in image synthesis, can reduce
    physically verified success. Because DOE tags correspond to coupled
    threshold events in a binary physical system, greater model confidence does
    not necessarily imply a more valid design.

\end{itemize}

\subsection{Contributions}

This paper makes the following contributions.

\begin{enumerate}[leftmargin=*]

    \item \textbf{A physics-labeled DOE dataset and structured optical label
    space.}
    We introduce binary DOE datasets at multiple simulation resolutions. A
    shared angular-spectrum oracle assigns six calibrated and physically
    interpretable tags spanning central, annular, contrast, concentration, and
    uniformity properties.

    \item \textbf{A standardized proposal--verification benchmark.}
    We formulate DOE inverse design as target-conditioned mask discovery and
    compare random search, genetic search, conditional VAEs, conditional GANs,
    discrete diffusion, and discrete flow matching under common targets,
    budgets, and physics verification. The protocol measures first-hit cost,
    oracle efficiency, verified recall, robustness, and diversity.

    \item \textbf{A controlled test of compositional generalization.}
    We introduce soft held-out and hard excluded target combinations, separating
    generalization from unseen labels from generalization enabled by prior
    exposure to physically satisfying masks.

    \item \textbf{A public and extensible benchmark artifact.}
    We release the datasets, physics-oracle implementation, calibration and
    split manifests, baseline configurations, and training and evaluation code
    to support reproducible research in AI-assisted optical design.

    \item \textbf{Empirical guidance for scientific generative modeling.}
    We characterize when learned generators outperform search, how solution
    rarity governs that advantage, how physical exposure affects
    generalization, and why model settings should be selected through physical
    verification rather than image-domain conventions.

\end{enumerate}

%% file: sections/problem_formulation.tex
\section{Problem Formulation}
\label{sec:problem-formulation}

\subsection{Binary DOE Mask Space}

Let a DOE be represented by a $k$-dimensional binary mask
\begin{equation}
    \Kmask \in \Kspace=\pmspace^{k},
    \qquad
    |\Kspace|=2^{k}.
    \label{eq:mask-space}
\end{equation}
Each entry denotes one controllable unit, such as a ring, pixel, or meta-atom.
The exponential size of $\Kspace$ makes exhaustive enumeration infeasible at the
resolutions relevant to optical-chip design.

A forward physical process
\begin{equation}
    \forward:\Kspace\rightarrow\Yspace
\end{equation}
maps a mask to an optical response $Y=\forward(\Kmask)$, such as a field or
intensity distribution. For example,
\begin{equation}
    Y=I_{\Kmask}(x,y,z),
    \qquad
    I_{\Kmask}(x,y,z)=|E_{\Kmask}(x,y,z)|^{2}.
\end{equation}
The benchmark requires a deterministic, versioned forward oracle rather than a
one-to-one design map. Even if the full simulated response distinguishes masks
under a chosen simulator, extracted properties and tags are deliberately
many-to-one: several masks may satisfy the same optical target. A method
succeeds by finding any verified mask for a target, not by recovering a unique
design.

\subsection{Physics-Labeled Targets}

Let $\propmap:\Yspace\rightarrow\Zspace$ extract design-relevant optical
properties, and let $F=\propmap\circ\forward$ be the mask-to-property map. In the
benchmark instance studied here, continuous properties are converted into a
multi-hot tag vector
\begin{equation}
    \tagvec \in \zerone^{K},
    \qquad K=6,
\end{equation}
with tags \otag{peak}, \otag{dark}, \otag{ring}, \otag{focus},
\otag{bright}, and \otag{uniform}, distinguishing center-bright/center-dark
profiles, outer-ring behavior, axial energy concentration, peak-to-average
contrast, and radial uniformity. A design query is specified by a target tag
vector $\tagvec^\star$.

The calibrated physics oracle
\begin{equation}
    \Tag(\Kmask;R,\vartheta)\in\zerone^{K}
\end{equation}
computes tags at simulation resolution $R$ with thresholds $\vartheta$. A mask is
a verified hit for target $\tagvec^\star$ if
\begin{equation}
    h(\Kmask;\tagvec^\star,R,\vartheta)
    =
    \mathbf{1}\!\left[
        \Tag(\Kmask;R,\vartheta)\supseteq \tagvec^\star
    \right],
    \label{eq:verified-hit}
\end{equation}
where $\supseteq$ is interpreted elementwise. This definition allows a generated
mask to satisfy additional tags, but every requested tag must be physically
verified by the oracle.

\subsection{Oracle-Efficient Benchmark Instance}

Conventional DOE design often searches over $\Kspace$: an evolutionary
algorithm, for instance, maintains a population, scores each candidate through
$\forward$ and $\propmap$, and updates the next generation, requiring on the
order of $N_{\mathrm{pop}}T$ forward calls for $N_{\mathrm{pop}}$ masks over $T$
iterations before verification. Learned generators instead amortize information
from labeled masks and reserve expensive oracle calls for verification.

The benchmark measures this distinction through first-hit cost. If an algorithm
proposes $\Kmask_1,\Kmask_2,\ldots$ and each proposal is verified by $\Tag$, then
\begin{equation}
    \tau(\tagvec^\star)
    =
    \min\{j\geq1:h(\Kmask_j;\tagvec^\star,R,\vartheta)=1\}.
    \label{eq:first-hit-time}
\end{equation}
The submitted object is therefore an ordered candidate stream with accounting
logs, not only the final mask. Reported metrics include first-hit index,
wall-clock time, oracle-call count, budgeted success, signed tag margins, and
Hamming diversity.

Formally, a benchmark instance is
\begin{equation}
    \mathcal{B}
    =
    (k,R,\vartheta,\mathcal{D}_{\mathrm{train}},
    \mathcal{D}_{\mathrm{val}},\mathcal{T}_{\mathrm{eval}},
    B_{\mathrm{oracle}},B_{\mathrm{time}}),
    \label{eq:benchmark-instance}
\end{equation}
where $k$ is the mask dimension of Eq.~\eqref{eq:mask-space}, i.e., the number
of controllable binary units (instantiated as the $N{=}320$ ring vector in
Section~\ref{sec:method}), $R$ is the simulation resolution, $\vartheta$ the
calibrated tag thresholds, $\mathcal{D}_{\mathrm{train}}$ and
$\mathcal{D}_{\mathrm{val}}$ are labeled mask-tag datasets,
$\mathcal{T}_{\mathrm{eval}}$ is the target set, and $B_{\mathrm{oracle}}$ and
$B_{\mathrm{time}}$ are budgets. Let
\begin{equation}
    \mathcal{S}(\tagvec^\star)
    =
    \{\Kmask\in\Kspace:
    h(\Kmask;\tagvec^\star,R,\vartheta)=1\}
\end{equation}
denote the oracle-defined support of target $\tagvec^\star$. Targets with no
verified support in the declared oracle pool are documented but excluded from
ranking. Scored targets are partitioned into interpolation and extrapolation
regimes. Scores are comparable only for a fixed $\mathcal{B}$: oracle,
thresholds, splits, targets, budgets, tolerances, and log schema. Any change
defines a new benchmark variant; methods change only the proposal algorithm.

%% file: sections/method.tex
\begin{figure*}
\vspace{-5mm}
\centering
\includegraphics[width=0.85\textwidth]{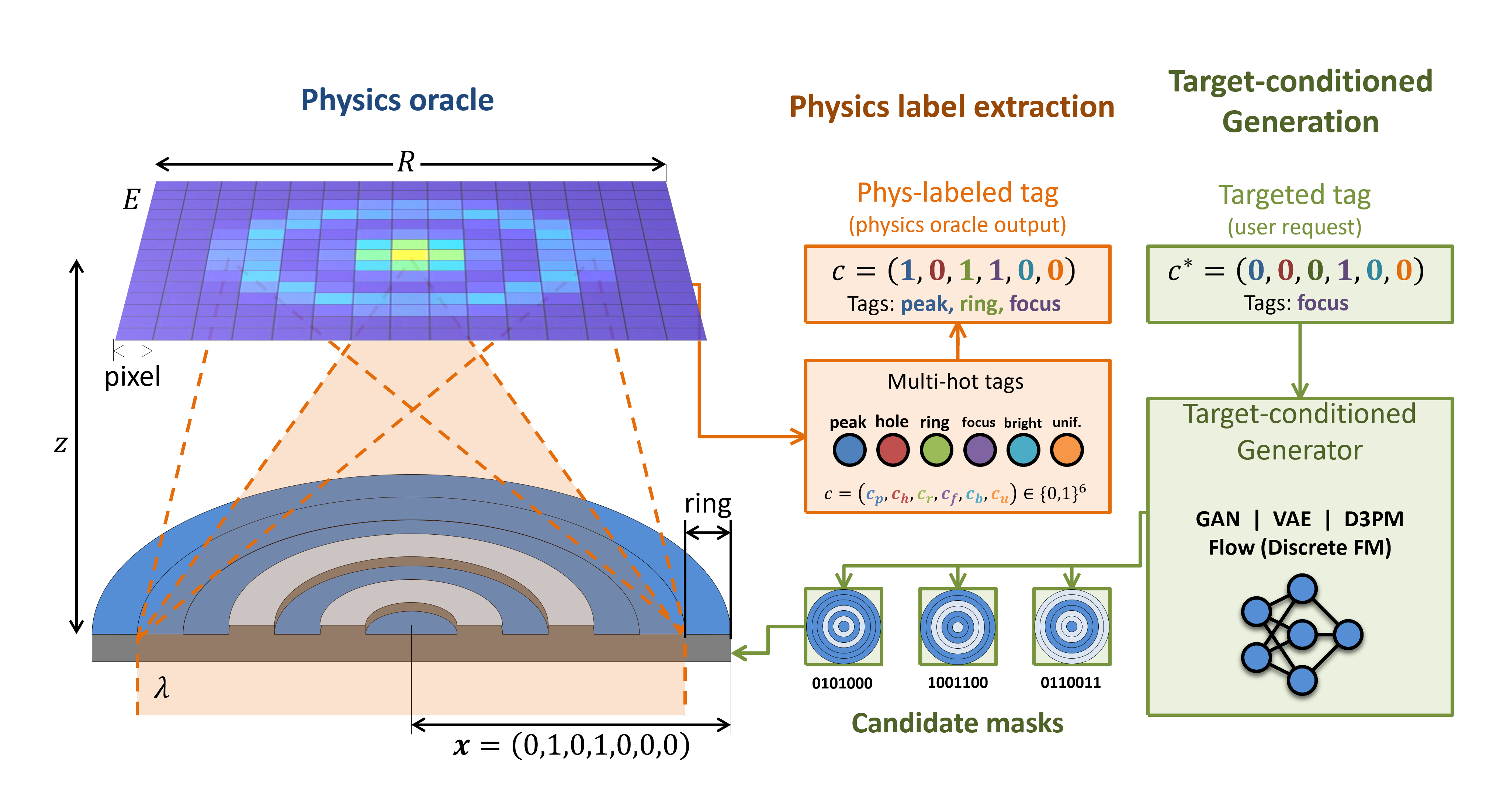}
\caption{Overview of the physics-labeled DOE benchmark. A binary ring-mask design $\Kmask$ is rasterized and propagated through the physics oracle at wavelength $\lambda$ and distance $z$, producing an $R \times R$ optical field $E$. A folded radial profile is extracted from the field and thresholded to obtain a multi-hot label over six calibrated optical properties: \otag{peak}, \otag{dark}, \otag{ring}, \otag{focus}, \otag{bright}, and \otag{uniform}. Given a target tag vector $\tagvec^\star$
, conditional generators—including cGAN, cVAE, D3PM, and discrete flow matching—or search baselines produce a stream of candidate masks. Each candidate is verified by the same physics oracle, and evaluation records the first candidate whose verified tag set contains all requested properties, together with the corresponding oracle-call and wall-clock costs. }
\label{fig:overall}
\end{figure*}

\section{Dataset and Benchmark Construction}
\label{sec:method}

This section describes the dataset and benchmark components that enable
reproducible comparison of DOE generation methods. The dataset provides
physics-labeled mask--tag pairs, while the benchmark defines target queries,
verification rules, budgets, and evaluation protocols. The overall process is illustrated in Fig.~\ref{fig:overall}.

\subsection{Benchmark Design Principles}

The benchmark follows data-centric AI-for-science principles. Labels come from
an explicit physics oracle rather than human annotation, making their meaning
auditable; difficulty is resolution-aware, tracking simulation resolution, tag
calibration, and oracle cost jointly; and targets are compositional, spanning
observed and held-out optical behaviors. Unlike conventional generation
benchmarks, performance is measured by the efficiency of discovering physically
verified designs under a shared oracle. The released dataset stores masks, tags,
signed margins, oracle metadata, and split information for reproducible analysis
and extension to new resolutions or methods.

\subsection{Physics Oracle}

The DOE parameterization used in this benchmark is a binary ring vector
\begin{equation}
    \bm{m}\in\{-1,+1\}^{N}.
\end{equation}
For learning-based methods, masks are represented as binary vectors
\begin{equation}
    \maskbits=\frac{\bm{m}+\bm{1}}{2}\in\{0,1\}^{N}.
\end{equation}

Given a simulation resolution $R$, the oracle rasterizes the mask onto an
$R\times R$ grid, applies Gaussian illumination $E_g$, and computes the
propagated optical field using FFT-based angular-spectrum scalar diffraction
\cite{goodman2005fourier}:
\begin{equation}
    E=
    \left|
    \mathcal{F}^{-1}
    \left[
    \mathcal{F}(E_g\odot\bm{m}_{R})\odot H
    \right]
    \right|
    \in\mathbb{R}^{R\times R},
    \label{eq:fresnel-oracle}
\end{equation}
where $\bm{m}_{R}$ is the rasterized mask and $H$ is the transfer function
\begin{equation}
    H(k_x,k_y)
    =
    \exp
    \left(
    iz
    \sqrt{
    (2\pi/\lambda)^2-k_x^2-k_y^2
    }
    \right).
    \label{eq:transfer-function}
\end{equation}
Here $\lambda$ is the illumination wavelength, $z$ is the propagation distance,
and $(k_x,k_y)$ are FFT spatial frequencies. Evanescent components decay
through the principal complex square root. The dominant computational cost is
$\mathcal{O}(R^2\log R)$, motivating oracle-efficient evaluation.

\subsection{Resolution-Aware Label Formulation}

The oracle reduces each radially symmetric response to five scalar statistics of
the folded radial profile---center contrast $c$, ring and focus energy ratios,
peak brightness, and a uniformity coefficient of variation---computed with
resolution-scaled inner/outer radii $r_{\mathrm{in}}{=}\mathrm{round}(R/6)$ and
$r_{\mathrm{out}}{=}\mathrm{round}(R/4)$ (exact definitions in
\Cref{app:tag-stats}). Thresholding these yields the multi-hot tag vector
$\tagvec\in\{0,1\}^{K}$ ($K{=}6$): \otag{peak}, \otag{dark}, \otag{ring},
\otag{focus}, \otag{bright}, and \otag{uniform}. A tag fires when its statistic
clears a calibrated threshold in the tag's direction---\otag{peak}, \otag{ring},
\otag{focus}, \otag{bright} upper-tail ($\ge$) and \otag{dark}, \otag{uniform}
lower-tail ($\le$)---so \otag{peak}$/$\otag{dark} and
\otag{bright}$/$\otag{uniform} form opposing pairs. Combinations that are
physically rare or unreachable at a given resolution are recorded in the
metadata; the focus statistic serves as the central-energy validity measure.

\subsection{Threshold Calibration and Data Collection}

Thresholds are calibrated independently at each resolution so that each tag
occurs at a controlled rate $\rho$ under random masks. This converts tags into
rare but comparable physical events rather than manually selected categories.

After calibration, rejection sampling constructs the dataset using the same
subset relation as evaluation. A sampled mask is assigned to a single-tag
bucket if the corresponding tag is present, and to a two-tag bucket if both
requested tags are present. The stored label is the requested bucket label,
which may be a subset of the full oracle tag vector. This design matches the
evaluation rule because a candidate is accepted whenever it contains all
requested properties.

The collection strategy enables two forms of generalization evaluation.

\emph{Soft held-out combinations} are not assigned dedicated training labels,
but masks satisfying these combinations remain present through single-tag
records. Therefore, the model observes the underlying physics without seeing
the explicit joint label.

\emph{Hard excluded combinations} are removed entirely: masks satisfying these
combinations are rejected during collection. These targets therefore require
extrapolation beyond observed physical configurations.

All records store the mask, stored label, resolution, thresholds, oracle version,
and sampling metadata. The benchmark additionally records tag coverage,
margins, validity statistics, duplicate rates, and cross-resolution relabeling
results to distinguish physical infeasibility from algorithmic failure.

\paragraph{Target curation and split control.}

Candidate targets are screened using calibration and collection statistics.
Targets without verified support are excluded from ranking, while sparse targets
retain rarity metadata. Training and validation masks are disjoint, and
extrapolation targets contain no matching supervised records. Hyperparameter
selection uses only training and validation splits. Candidate hashes and
nearest-neighbor distances are recorded to distinguish generation from
retrieval.

\subsection{Benchmark Tasks}

The benchmark evaluates target-conditioned mask discovery. A method receives
training data, validation data, target tags $\tagvec^\star$, resolution $R$,
thresholds $\vartheta$, and declared oracle/time budgets. It trains using the
provided data and returns an ordered candidate stream for each evaluation
target.

A candidate counts as a success only after verification by the shared oracle.
The task therefore differs from standard supervised prediction: the objective is
to discover any physically valid mask rather than reproduce a hidden ground
truth design. Multiple masks may satisfy the same target.

Each run records the complete candidate stream, including duplicates, invalid
proposals, exact matches to training masks, and oracle verification results.
This prevents post-processing from hiding failed proposals and enables analysis
of retrieval versus generation.

\subsection{Methods Compared}

The benchmark compares classical search and generative approaches under the
same oracle:

\begin{itemize}
    \item Random search and genetic algorithms using oracle-derived fitness;
    \item conditional VAEs and GANs (cVAE, cGAN) with target embeddings;
    \item binary discrete diffusion models (D3PM)
    \cite{ho2020denoising,austin2021structured};
    \item absorbing-state discrete flow matching using the same transformer
    backbone as D3PM.
\end{itemize}

\subsection{Evaluation Protocol}

Evaluation follows the first-hit protocol of \Cref{sec:problem-formulation}:
methods generate candidates, the oracle verifies each
($\Tag(\bm{m};R,\vartheta)\supseteq\tagvec^\star$), and evaluation terminates at
the first verified hit or when the budget is exhausted. Reported metrics are
budgeted success and censoring rate, first-hit oracle calls and wall-clock time,
tag recall and signed margins, and Hamming diversity and duplicate rate,
stratified by resolution, target regime, and seed with bootstrap confidence
intervals over paired target--seed evaluations. \emph{Closed-data} runs use only
the released datasets and oracle and define the primary ranking; \emph{open-method}
runs disclose additional data, simulators, surrogates, or computation. A valid
submission is a replayable candidate transcript with oracle usage and ordering
fully recorded, not only a final mask.

%% file: sections/experiments.tex
\section{Benchmark Experiments}
\label{sec:experiments}

We present a benchmark study of physics-verified DOE mask design that compares
method families rather than centering on a single model (technical details
deferred to \Cref{app:exp-details}), organized around five questions:
\begin{enumerate}
    \item Which tag combinations are feasible under the calibrated oracle, and
    which are physically unreachable?
    \item Do conditional generators compose held-out combinations from labels
    alone, or from physical exposure to satisfying masks (\emph{soft} versus
    \emph{hard} exclusion)?
    \item How do learned generators compare with search under a shared
    first-hit protocol, and how does the gap scale as oracle calls grow more
    expensive?
    \item Do image-domain generator rankings and guidance defaults transfer to
    physics-verified binary mask design?
    \item How does the generative advantage scale with \emph{target rarity},
    whether rarity is driven by design dimensionality or by the strictness of
    the acceptance criteria?
\end{enumerate}
\textbf{Overview.} Three headline experiments answer these questions:
Experiment~1 measures compositional generalization on a soft-versus-hard split
at fixed resolution, Experiment~2 measures first-hit oracle efficiency across
resolutions, and Experiment~3 measures how the first-hit gap scales with target
rarity, sweeping mask dimension under fixed acceptance criteria and criterion
strictness at fixed dimension.

\subsection{Experimental Setup}
\label{sec:exp-setup}

\begin{table}
\caption{Released datasets. Thresholds are calibrated per resolution to a
$\rho=1\%$ single-tag firing rate under random masks; single-tag buckets hold
$30{,}000$ masks per tag, two-tag buckets $10{,}000$ per feasible combination.
Oracle cost is the CPU time of one angular-spectrum forward evaluation (batch-16 mean).}
\label{tab:dataset}
\begin{tabular}{lccc}
\toprule
 & $R{=}500$ & $R{=}1000$ & $R{=}4000$ \\
\midrule
Records & $200{,}000$ & $240{,}000$ & $190{,}000$ \\
Labeled two-tag comb. & 2 & 6 & 1 \\
Soft held-out comb. & 2 & --- & --- \\
Hard excluded comb. & 2 & --- & --- \\
Oracle cost / mask & $30$\,ms & $131$\,ms & $2488$\,ms \\
\bottomrule
\end{tabular}
\end{table}

\begin{figure*}
\centering
\includegraphics[width=\textwidth]{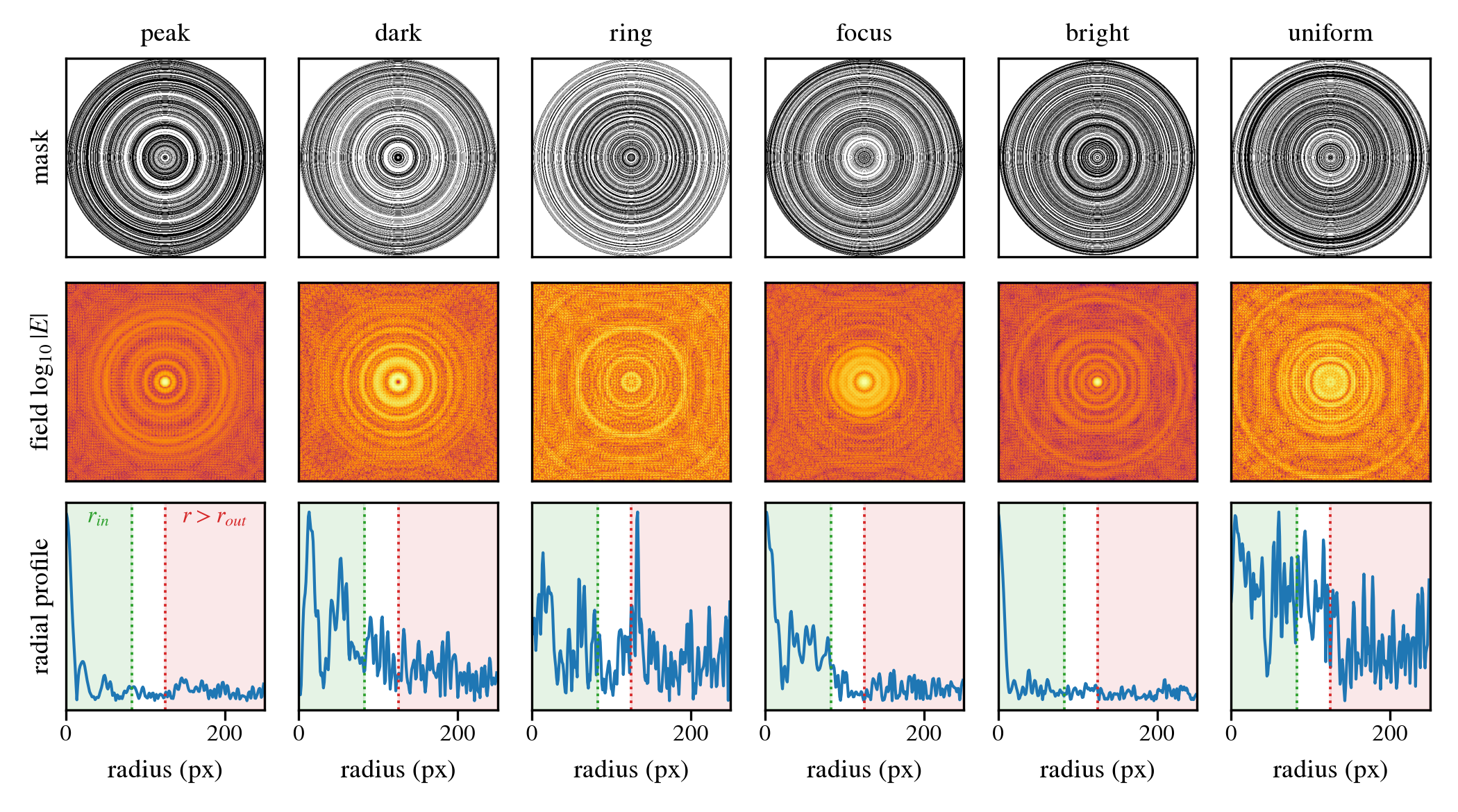}
\caption{Verified dataset examples at $R{=}500$, one per tag (columns): binary
ring mask (top), propagated field intensity on a log scale (middle), and the folded
radial half-profile used by the tag criteria (bottom; green shading marks the
$r<R/6$ inner disk, red the $r>R/4$ outer ring), which makes each tag's
signature directly visible.}
\label{fig:tag-examples}
\end{figure*}

\paragraph{Datasets and oracle.} \Cref{tab:dataset} summarizes the release; one
verified example per tag is shown in \Cref{fig:tag-examples}. All methods share,
at each resolution, the training records, the per-resolution calibrated
thresholds, and the angular-spectrum verification oracle. A mask probe answers question~1
(\Cref{app:exp-details}): six tag pairs, including the three designed opposing
pairs \otag{peak}+\otag{dark}, \otag{ring}+\otag{focus}, and
\otag{bright}+\otag{uniform}, never co-occur and are left unscored, as are all
three-tag combinations; the feasible two-tag combinations span nearly two orders
of magnitude in base rate ($\otag{peak}+\otag{bright}\approx0.60\%$ down to
$\otag{focus}+\otag{bright}\approx0.011\%$). At $R{=}500$ the corpus implements
the generalization split of \Cref{sec:method}: \otag{peak}+\otag{bright} and
\otag{focus}+\otag{bright} are labeled; \otag{peak}+\otag{focus} and
\otag{ring}+\otag{uniform} are \emph{soft} held out (never labeled, physically
present); and \otag{dark}+\otag{focus} and \otag{dark}+\otag{uniform} are
\emph{hard} excluded (physically absent). Re-verifying the release confirms the
premise---$511$ and $524$ single-tag masks satisfy the two soft pairs
respectively, versus zero for either hard pair. At $R{=}1000$ six of the nine
feasible combinations are labeled; at $R{=}4000$ only \otag{peak}+\otag{bright} fits the
collection budget, so the rest are evaluated zero-shot.

\paragraph{Compared methods.} We compare six families under the shared oracle:
\textbf{Random} (uniform masks), \textbf{GA} (bit-flip genetic search),
\textbf{cVAE} and \textbf{cGAN} (multilayer-perceptron (MLP) generators with additive per-tag label
embeddings), and \textbf{D3PM} and \textbf{Flow}, which share one transformer
backbone conditioned on the multi-hot tag vector and differ only in generative
paradigm (binary discrete diffusion versus absorbing-state discrete flow
matching). One learned model per method is trained per resolution (12 models total).
Architectures, capacities, and training settings are given in
\Cref{app:exp-details}.

\paragraph{Guidance.} Guidance scale and step count for D3PM and Flow are
tuned on training-supported targets only and frozen for all evaluations
($\mathrm{gs}=2$, 50 steps); DOE generation prefers this moderate scale, far
below image-domain defaults (full sweep and discussion in
\Cref{app:exp-details}).

\subsection{Experiment 1: Soft-versus-Hard Compositional Generalization}
\label{sec:exp1}

\begin{figure}
\centering
\includegraphics[width=\columnwidth]{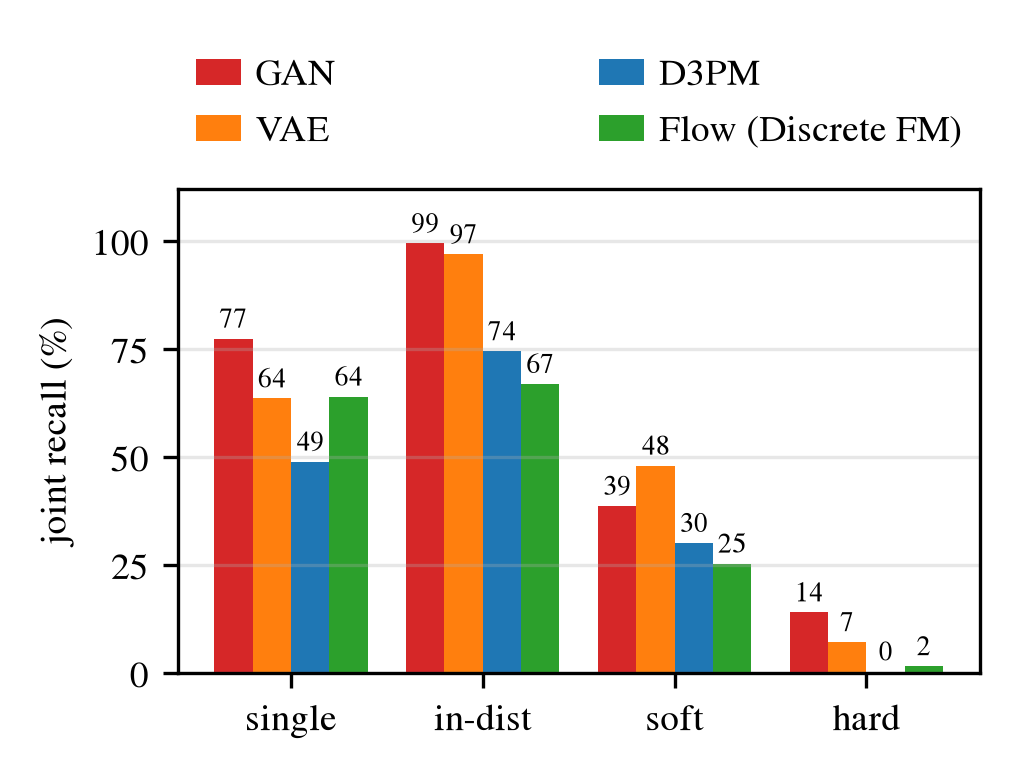}
\caption{Experiment 1 ($R{=}500$): mean verified joint recall by target class.
All four generators recall soft targets (physically seen, never labeled) far
better than hard targets (never physically seen), indicating that
compositional success is dominated by unlabeled physical exposure rather than
symbolic label recombination.}
\label{fig:exp1}
\end{figure}

\Cref{fig:exp1} summarizes Experiment~1 (the full per-target table is
\Cref{tab:exp1} in \Cref{app:exp-details}); three observations follow.

\paragraph{Soft $\gg$ hard for every generator.} Mean recall drops from soft to
hard for all four generators---$38.7\to14.0\%$ (cGAN, $2.8\times$),
$48.0\to7.1\%$ (cVAE, $6.8\times$), $30.1\to0.3\%$ (D3PM, $100\times$), and
$25.3\to1.5\%$ (Flow, $17\times$). Because soft and hard targets have comparable
base rates (the hard pair is in fact slightly easier for random search), the gap
isolates physical exposure: roughly 500 unlabeled satisfying masks per soft
combination suffice for substantial zero-shot recall, whereas label-only
composition largely fails.

\paragraph{Architecture matters most in the hard regime.} The MLP generators
with additive label embeddings retain nontrivial hard-target recall (cGAN
$23.4\%$ on \otag{dark}+\otag{focus}), while the transformer-based D3PM and Flow
collapse to near zero: additive embeddings place unseen label sums in the span
of training conditions, whereas token-level concatenation of multi-hot vectors
does not extrapolate to unseen bit patterns.

\paragraph{Soft generalization also requires competent constituents.}
\otag{peak}+\otag{focus} is recalled well by all methods (50--96\%), but
\otag{ring}+\otag{uniform} fails universally ($\le2.2\%$): its constituent tags
are themselves the weakest single-tag targets, so exposure alone cannot rescue a
combination whose parts the model barely generates.

\paragraph{Margins and diversity.} Recall hides a robustness--diversity
tradeoff: the MLP generators clear thresholds by wide margins at slightly
reduced diversity, whereas D3PM and Flow keep near-random diversity but satisfy
targets only marginally---and on \otag{dark}+\otag{uniform} D3PM's diversity
collapses at zero recall (mode collapse under an infeasible condition). The
signed-margin and Hamming-diversity diagnostics are given in
\Cref{app:exp-details}.

\subsection{Experiment 2: Resolution and Oracle-Cost Study}
\label{sec:exp2}

\begin{figure*}[t]
\centering
\begin{minipage}[t]{0.49\textwidth}
\centering
\includegraphics[width=\linewidth]{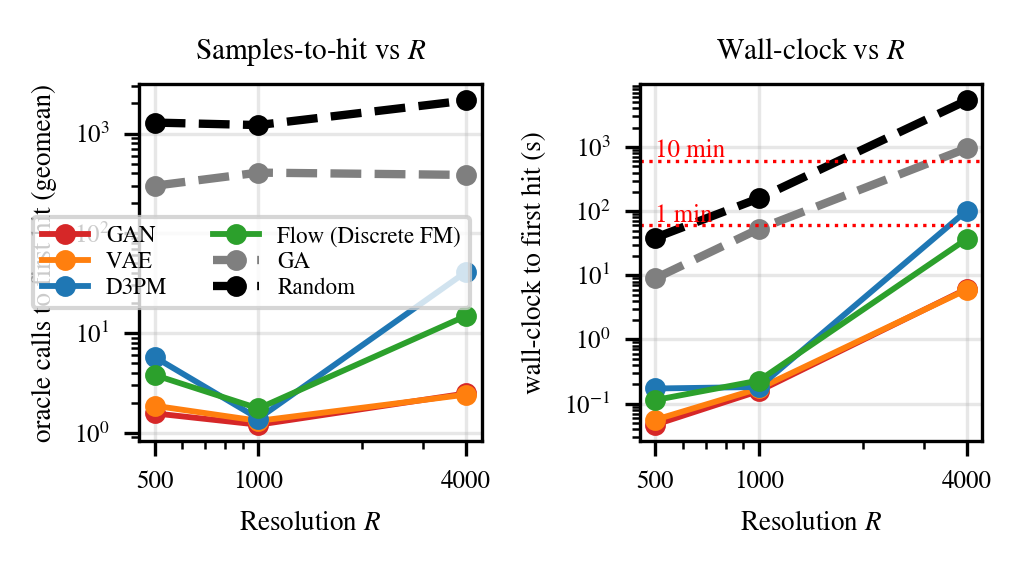}
\caption{Experiment 2 (geometric mean over the four two-tag targets of
\Cref{tab:firsthit}). \textbf{Left}: oracle calls to first hit are flat in $R$;
the $\sim$two-order-of-magnitude generative-vs-search gap is resolution
independent. \textbf{Right}: wall-clock (calls $\times$ per-call cost) diverges---at
$R{=}4000$ search needs minutes to hours per hit, generators seconds.}
\label{fig:exp2}
\end{minipage}\hfill
\begin{minipage}[t]{0.49\textwidth}
\centering
\includegraphics[width=\linewidth]{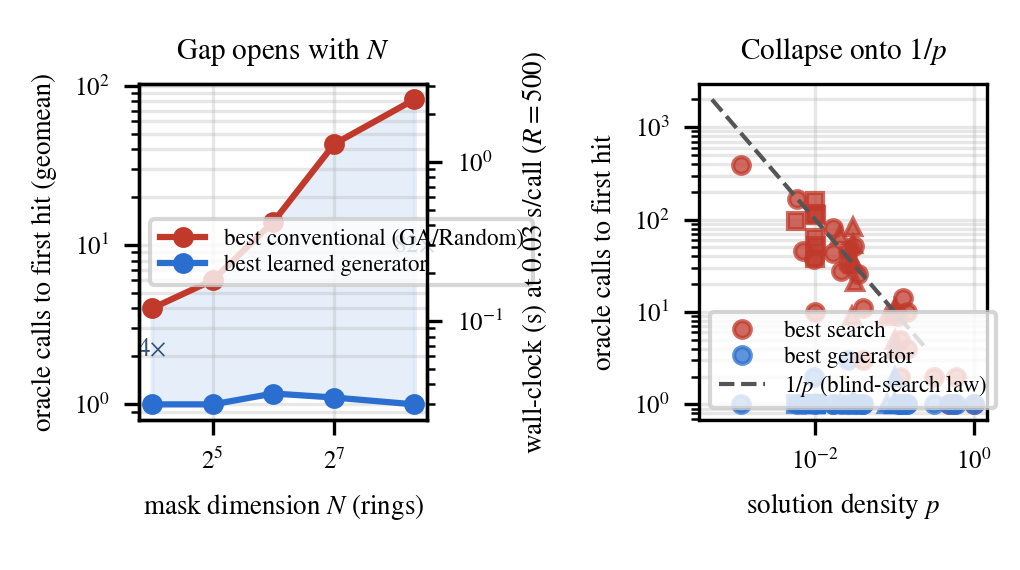}
\caption{Experiment 3 (geometric mean over the seven-target suite). \textbf{Left}:
at fixed $R{=}500$, $N{=}320$, $\rho{=}1\%$ criteria, raising $N$ drives best
search from $4$ to $82$ calls while generators stay near $1$ (gap
$4\times\!\to\!82\times$; right axis: wall-clock). \textbf{Right}: pooling
per-target $(p,\text{calls})$ from both arms, search tracks the $1/p$ blind-search
law while generators stay flat---rarity $p$, not $|\Omega|{=}2^N$, governs the
gap.}
\label{fig:exp3}
\end{minipage}
\end{figure*}

Experiment~2 fixes the protocol across resolutions and reports the
device-independent quantity, \emph{oracle calls to first verified hit}, together
with wall-clock time reconstructed as calls times the measured per-call cost of
\Cref{tab:dataset}. Three observations follow.

\paragraph{The call-efficiency gap is large and resolution independent.} On
\otag{peak}+\otag{bright} the GA needs $124/109/130$ calls at $R{=}500/1000/4000$
while every generator needs $\approx1$: a $110$--$130\times$ ratio that does not
grow with $R$ (\Cref{tab:firsthit}, \Cref{fig:exp2} left). Aggregated over the
four targets, generators average $1$--$41$ calls, the GA $299$--$405$, and random
search $1200$--$2100$.

\paragraph{Expensive oracles turn the constant ratio into infeasibility.}
Because wall-clock cost is calls times per-call cost, the ratio that is
negligible at $R{=}500$ (GA hits in $3$--$14$\,s) becomes prohibitive at
$R{=}4000$: the GA needs $5.4$ to $40$ minutes and random search up to $4.8$
hours, while cGAN and cVAE reach verified hits in $2.5$--$28$\,s
(\Cref{fig:exp2} right). This is an \emph{absolute-feasibility} effect, not a
growing ratio: learned proposals amortize the oracle because generation never
consults it.

\paragraph{Failure modes appear at high resolution for zero-shot targets.} D3PM
exhausts the 8000-call budget on \otag{dark}+\otag{focus} at $R{=}4000$ in all 10
trials (its verified recall on this target is zero) and Flow needs $272$ calls,
while cGAN and cVAE stay reliable ($3.3$ and $11.3$ calls). First-hit efficiency
thus inherits, and amplifies, the compositional-generalization failures of
Experiment~1.

\subsection{Experiment 3: Rarity Drives the Generative Advantage}
\label{sec:exp3}

Experiment~3 asks whether the generative advantage is a function of \emph{target
rarity} and, if so, whether rarity must come from design dimensionality or can be
induced at fixed dimension by tightening the criteria. We reach low solution
density $p$ along two independent axes at $R{=}500$: \textbf{Arm~A} freezes the
absolute acceptance criteria at the $N{=}320$, $\rho{=}1\%$ calibration and sweeps
the mask dimension $N\in\{16,32,64,128,320\}$; \textbf{Arm~B} fixes $N{=}320$ and
relaxes the calibration target to $\rho\in\{10\%,3\%,1\%\}$. Both arms share the
$N{=}320$, $\rho{=}1\%$ endpoint, and every condition is \emph{matched}: masks are
re-collected and all four generators re-trained under that condition's own
criteria, so labeling, training, and evaluation apply one decision rule
(\Cref{app:exp-details}). Three observations follow.

\paragraph{The gap grows monotonically with rarity---along either axis.} In
Arm~A, holding the criteria fixed while raising $N$ lowers the geometric-mean
solution density from $p{=}0.21$ to $0.009$, and the best conventional searcher
climbs from $4.0$ to $82.1$ oracle calls to first hit while the best generator
stays at $1.0$--$1.2$; the aggregate gap widens
$4.0\times\!\to\!6.0\times\!\to\!12\times\!\to\!39\times\!\to\!82\times$
(\Cref{fig:exp3}, left). Arm~B reproduces the same escalation without touching
$N$: tightening the calibration from $10\%$ to $1\%$ drops $p$ from $0.097$ to
$0.009$ and opens the gap $5.9\times\!\to\!35\times\!\to\!82\times$. The
generative advantage is thus not intrinsic to large masks; it is a response to
rarity that either axis can supply.

\paragraph{Solution density, not dimensionality, is the governing variable.} The
two arms line up where their densities do: Arm~A at $N{=}32$ and Arm~B at
$\rho{=}10\%$ reach nearly the same density ($p{\approx}0.097$) and nearly the
same gap ($6.0\times$ vs.\ $5.9\times$), despite a tenfold difference in mask
dimension. Pooling every per-target first-hit count from both arms against its
measured density (\Cref{fig:exp3}, right), search follows the $1/p$ expectation of
blind sampling while generators remain flat near a single call: first-hit cost is
set by how rare a satisfying mask is under the active criteria, not by the raw
configuration count $|\Omega|{=}2^N$. This complements Experiment~2, where the gap
was constant across resolution at fixed rarity---here, holding resolution and even
dimension fixed, the gap moves with rarity alone.

\paragraph{Amortization sharpens under expensive oracles.} Because a generator
consults the oracle only to verify its proposal, its first-hit cost is essentially
rarity-independent, whereas search cost scales as $1/p$. At the shared $N{=}320$,
$\rho{=}1\%$ endpoint this is an $82\times$ call ratio; converted to wall-clock at
the $R{=}4000$ oracle cost of \Cref{tab:dataset} it is $204$\,s per verified hit
for search versus $2.5$\,s for the generator. Rarer targets---exactly the regime
where physics-verified design is hardest---are where learned proposals help most.

\subsection{Benchmark Insights}

Four takeaways cut across the three experiments. The learned-vs-search
oracle-call advantage is $\sim$two orders of magnitude and resolution
independent (Experiment~2), becoming an absolute-feasibility gap as per-call
cost rises. It is governed by target rarity, not raw design size: lowering
solution density $p$---by enlarging the mask or tightening the criteria---widens
the first-hit gap from $4\times$ to $82\times$ along the $1/p$ blind-search law
(Experiment~3). Compositional generalization is driven by physical exposure, not
label recombination, so label-only held-out benchmarks overstate symbolic
composition. Finally, no generator dominates---additive-embedding MLPs (cGAN,
cVAE) extrapolate most robustly while diffusion and flow collapse on never-seen
combinations---and recall alone hides the thin margins and mode collapse behind
these numbers. Best-of-$M$ and additional search baselines (particle swarm,
differential evolution, surrogate ranking) are left to future revisions.

%% file: sections/related_work.tex
\section{Related Work}
\label{sec:related-work}

\paragraph{DOE and optical inverse design.}
Diffractive optical elements shape wavefronts for imaging, spectral control, and
integrated photonics
\cite{gerchberg1972practical,lee1979binary,kazanskiy2026wavelength,lin2018all};
binary radial masks such as super-oscillatory lenses are canonical targets
\cite{chen2019superoscillation,diao2016controllable,li2023superresolution}.
Classical design treats the mask as a discrete search variable
\cite{seldowitz1987synthesis,kennedy1995particle,goldberg1989genetic}, with cost
dominated by forward-simulation feedback; adjoint methods instead scale
differentiable parameterizations
\cite{lalaukeraly2013adjoint,piggott2015inverse,su2018fully}.

\paragraph{Learning and benchmarks.}
Machine learning adds surrogates and target-conditioned generators---conditional
VAEs and GANs, and discrete diffusion and flow models
\cite{molesky2018inverse,ma2021deep,liu2021tackling,liu2018training,kingma2014auto,goodfellow2014generative,jiang2019global,ho2020denoising,austin2021structured,zhang2023diffusion}.
Fixed-data AI-for-science benchmarks
\cite{dunn2020benchmarking,chanussot2021open,takamoto2022pdebench,trabucco2022design}
and datasheet/FAIR norms \cite{wilkinson2016fair,gebru2021datasheets} motivate
our protocol; unlike them, we evaluate these families under a shared physics
oracle and score an ordered stream of physically verified masks by first-hit
cost. A comprehensive treatment appears in \Cref{app:related-work-full}.

%% file: sections/conclusion.tex
\section{Discussion and Conclusion}
\label{sec:discussion}

This work reframes DOE inverse design as a reproducible AI-for-Science
benchmark rather than a contest between optimizers. Its contribution is
a shared evaluation substrate---a physics-defined label space, a
versioned angular-spectrum oracle, standardized target splits, and a first-hit
protocol---under which performance differences reflect the learning
method, not the simulator, objective, or metric. The setting also
sharpens a distinction from ordinary generative modeling: scientific
designs are judged by expensive physical verification, not perceptual
similarity, so the right figure of merit is oracle efficiency and
verified success under a budget rather than sample quality.

Because many inverse-design problems---in optics, materials, and
chemistry---share this shape (a costly forward simulator, many solutions
per target, and an offline-learning/online-verification tradeoff), the
benchmark serves as a template beyond DOEs. Within its current scope it
is deliberately simplified: binary radial masks, a scalar diffraction
oracle, and a six-tag interface that abstracts continuous objectives
such as efficiency, sidelobe suppression, and fabrication tolerance. Our
rarity study (\Cref{sec:exp3}) reaches solution densities of
$p\approx0.009$ but stops there; the extreme-rarity regime
($p\ll10^{-3}$), richer simulators, continuous objectives, and
fabrication-aware constraints remain for future versions.

By making targets, verification cost, and generalization regimes
explicit, the benchmark enables systematic, reproducible comparison of
oracle-efficient inverse-design methods, and we hope it supports
cumulative progress in AI-assisted optical design.

%% file: appendix/appendix-related-work.tex
\section{Extended Related Work}
\label{app:related-work-full}

This appendix expands the condensed treatment of \Cref{sec:related-work} into a
comprehensive discussion of the three threads that situate our benchmark.

\subsection{DOE and Optical-Chip Design}

Diffractive optical elements shape wavefronts through diffraction,
interference, and phase or amplitude modulation, and are used in compact
spectral control, imaging, communications, displays, and integrated photonic
systems \cite{gerchberg1972practical,lee1979binary,kazanskiy2026wavelength}. Binary amplitude or phase masks are
especially relevant for optical-chip settings because they align with discrete
layout variables and lithographic constraints. Diffractive layers have also
been used as learned optical processors \cite{lin2018all}. Super-oscillatory lenses are one
important DOE target, with applications ranging from subwavelength imaging to
optical needles
\cite{toraldo1955resolving,berry2006superoscillations,rogers2012superoscillatory,chen2019superoscillation,yuan2014planar}. Binary ring
masks have been optimized using binary particle swarm optimization
\cite{diao2016controllable}, and later work has used genetic algorithms to
balance spot size, sidelobe suppression, chromatic behavior, and depth of focus
\cite{li2023superresolution}. These examples motivate the broader binary DOE
mask design benchmark studied here.

\subsection{Search and Learning for Optical Design}

Conventional binary-mask design often treats the mask as a discrete search
variable. Direct binary search, evolutionary algorithms, particle swarm
optimization, genetic algorithms, differential evolution, and related population
methods handle non-differentiable binary variables naturally
\cite{seldowitz1987synthesis,kennedy1995particle,goldberg1989genetic}. Their cost, however, is dominated by feedback from the
forward simulator: each generation needs physical evaluations before the search
state can be updated. This becomes increasingly limiting as the mask dimension,
objective complexity, or simulation resolution grows.

Gradient and adjoint photonic design provide another scalable lineage for
differentiable parameterizations and compact on-chip components
\cite{lalaukeraly2013adjoint,piggott2015inverse,su2018fully}.
Machine learning offers complementary tools for optical design: forward
surrogates, target-conditioned predictors, generative models, uncertainty
estimation, and physics-informed acceleration
\cite{molesky2018inverse,ma2021deep,liu2021tackling,jiang2021deep,wiecha2021deep}. Tandem networks
and surrogate optimization can rank candidates through learned response models
before true verification
\cite{liu2018training,snoek2012practical,shahriari2016taking}. Conditional
GANs, VAEs, and diffusion models can sample structures for a requested response
\cite{kingma2014auto,goodfellow2014generative,liu2018generative,jiang2019global,ho2020denoising,austin2021structured}.
Recent diffusion methods show promise for photonic and metasurface design
\cite{zhang2023diffusion,hen2026diffusion,mondal2026mxdiffusion}. This benchmark
evaluates these families under a shared oracle rather than assuming one dominant
model class.

This distinction matters for benchmark design. Many optical design papers
optimize one device family with one pipeline, making gains hard to attribute. We
instead fix labels, splits, targets, oracle accounting, and logs. Unlike a static
supervised dataset, success means proposing any physically verified mask for a
requested target under a declared oracle budget, so candidate ordering,
duplicates, first-hit cost, and verifier reproducibility are part of the task.

\subsection{Scientific Benchmarks}

AI-for-science benchmarks such as Matbench, Open Catalyst, and PDEBench show the
value of fixed data, splits, metrics, and simulator or curation rules for
community comparison \cite{dunn2020benchmarking,chanussot2021open,
takamoto2022pdebench}. Offline model-based optimization benchmarks such as
Design-Bench standardize design tasks with static data, reference methods, and
oracle-based evaluation \cite{trabucco2022design}. Our benchmark follows this
line but changes the evaluation unit: a method is scored by an ordered stream of
binary DOE masks, and success requires a physically verified hit for a requested
tag combination under an oracle budget. Dataset and model documentation
frameworks further emphasize intended use, provenance, limitations, licensing,
and maintenance \cite{wilkinson2016fair,bender2018data,gebru2021datasheets,mitchell2019model,paullada2021data}. These principles
motivate our fixed target manifests, interpolation and extrapolation splits,
first-hit protocol, Hamming-diversity diagnostics, artifact schemas, and
versioned verifier.

%% file: appendix/appendix.tex
\section{Physics-Oracle Implementation Details}
\label{app:physics-impl}

This appendix fixes the numeric constants, rasterization, and feature-statistic
formulas behind the oracle of \Cref{sec:method}, together with the pseudocode for
data generation, the diffusion baseline, and shared first-hit evaluation. The
main text keeps the dataset and comparison protocol in focus; the details here
make the released oracle bit-for-bit reproducible.

\subsection{Physical Constants and Rasterization}
\label{app:physics-constants}

\Cref{tab:physics-constants} lists the constants. The binary ring vector
$\Kmask\in\{-1,+1\}^{N}$ is rasterized onto the $R\times R$ grid by assigning each
pixel at radius $r$ to ring $i$ whenever $r<(D_R/N)(i+1)$ (pixels outside the mask
radius are set to $+1$). The illuminated field $E_0=E_g\odot\maskbits_R$ is
propagated by the angular-spectrum transfer function
\begin{equation}
H(k_x,k_y)=\exp\!\Big(i z\sqrt{(2\pi/\lambda)^2-k_x^2-k_y^2}\Big),\quad
|E|=\big|\mathcal{F}^{-1}\{\mathcal{F}\{E_0\}\,H\}\big|,
\end{equation}
with symmetric spatial-frequency grids $k_x,k_y$ (cost $\mathcal{O}(R^2\log R)$).
Because the mask, illumination, and $H$ are all radially symmetric, $|E|$ is
circularly symmetric to numerical precision, so the center row folded about its
true symmetry center is an \emph{exact} radial half-profile $\mathrm{rad}[k]$,
$k=0,\ldots,\lfloor R/2\rfloor$; all tag statistics are read from it cheaply.

\begin{table}[H]
\centering
\caption{Fixed physical parameters of the angular-spectrum oracle (identical across
resolutions; only the sampling grid $R$ changes).}
\label{tab:physics-constants}
\begin{tabular}{@{}lll@{}}
\toprule
Symbol & Value & Meaning \\
\midrule
$\lambda$ & $1.4\,\mu\mathrm{m}$ & illumination wavelength \\
$z$ & $100\,\mu\mathrm{m}$ & propagation distance \\
$D$ & $20\,\mu\mathrm{m}$ & Gaussian-illumination width, $E_g=e^{-r^2/D^2}$ \\
window & $\pm60\,\mu\mathrm{m}$ & field half-width, sampled on an $R\times R$ grid \\
$N$ & $320$ & concentric rings in the mask \\
$D_R$ & $60\,\mu\mathrm{m}$ & mask radius; ring width $D_R/N=0.1875\,\mu\mathrm{m}$ \\
\bottomrule
\end{tabular}
\end{table}

\subsection{Tag Feature Statistics and Signed Margins}
\label{app:tag-stats}

With inner-disk radius $k_i=\mathrm{round}(R/6)$, outer-ring radius
$k_o=\mathrm{round}(R/4)$, and 2-D annulus area weights $w_k\propto k$, the five
scalar statistics behind the six tags (\Cref{sec:method}) are
\begin{align}
c &= \mathrm{rad}[0]-\textstyle\operatorname{mean}_{1\le k<k_i}\mathrm{rad}[k]
   &&\text{(peak\,$/$\,dark)},\\
s_{\mathrm{ring}} &= \textstyle\max_{k\ge k_o}\mathrm{rad}[k]\,/\,\operatorname{mean}_k\mathrm{rad}[k],\\
s_{\mathrm{focus}} &= \textstyle\big(\sum_{k<k_i}\mathrm{rad}[k]\,w_k\big)\big/\big(\sum_k\mathrm{rad}[k]\,w_k\big),\\
s_{\mathrm{bright}} &= \textstyle\max_k\mathrm{rad}[k]\,/\,\operatorname{mean}_k\mathrm{rad}[k],\\
s_{\mathrm{uni}} &= \textstyle\operatorname{std}_{k<k_o}\mathrm{rad}[k]\,/\,\operatorname{mean}_{k<k_o}\mathrm{rad}[k].
\end{align}
A mask receives a tag when its statistic clears the calibrated threshold in the
tag's direction (peak/ring/focus/bright are upper-tail $\ge$; dark/uniform are
lower-tail $\le$). The \emph{signed relative margin} used in the diagnostics
(\Cref{app:exp-margins}) and as the GA fitness driver
(\Cref{app:exp-baselines}) normalizes each criterion by its threshold magnitude,
$m_\tau=(q_\tau-\vartheta_\tau)/|\vartheta_\tau|$ for upper-tail tags and
$m_\tau=(\vartheta_\tau-q_\tau)/|\vartheta_\tau|$ for lower-tail tags, so
$m_\tau>0$ iff tag $\tau$ is satisfied and larger is more robust; for a
multi-tag target the reported margin is $\min_\tau m_\tau$ (weakest requested
tag).

\subsection{Calibration}
\label{app:physics-calibration}

At each resolution the six thresholds are set independently by drawing
$4\times10^{5}$ random $\pm1$ masks, evaluating the oracle, and taking the
empirical $(1-\rho)$- or $\rho$-percentile of each statistic (upper- vs.
lower-tail) with $\rho=1\%$ (\Cref{alg:threshold-calibration}). The oracle
forward batch is scaled to the resolution ($16384$ masks at $R\le200$ down to
$32$--$48$ at $R\ge2500$) purely for memory; thresholds are otherwise
resolution-independent by construction. Calibrated threshold values are shipped
with each dataset variant (\Cref{app:artifact-details}).

\section{Extended Mathematical Formulations}
\label{app:extended-formulation}

The main paper focuses on the benchmark instance used for evaluation. The same
notation also supports more classical target-matching formulations. Given a
continuous target property $\ztarget\in\Zspace$, a regularized design objective
can be written as
\begin{equation}
    \Kmask^{\star}
    =
    \operatorname*{arg\,min}_{\Kmask\in\pmspace^{k}}
    \loss\!\left(\propmap(\forward(\Kmask)),\ztarget\right)
    +\lambda\reg(\Kmask),
    \label{eq:app-main-objective}
\end{equation}
where $\loss$ measures target mismatch, $\reg$ is a fabrication or design
penalty, and $\lambda\geq0$. A weighted squared-error loss is
\begin{equation}
    \loss(F(\Kmask),\ztarget)
    =
    (F(\Kmask)-\ztarget)^{\mathsf{T}}
    W
    (F(\Kmask)-\ztarget),
    \label{eq:app-weighted-loss}
\end{equation}
with positive semidefinite $W$.

For one-dimensional masks, a simple transition regularizer is
\begin{equation}
    \reg(\Kmask)
    =
    \sum_{i=1}^{k-1}\mathbf{1}\!\left(K_i\neq K_{i+1}\right),
    \label{eq:app-transition-regularizer}
\end{equation}
which penalizes rapid neighboring changes. Fabrication or layout restrictions can
also be represented by a feasible set $\mathcal{C}\subseteq\Kspace$.

The design task can alternatively be stated as feasibility:
\begin{equation}
    \text{find }\Kmask\in\pmspace^{k}
    \quad\text{such that}\quad
    d\!\left(\propmap(\forward(\Kmask)),\ztarget\right)\leq\epsilon.
\end{equation}
The acceptable design set is
\begin{equation}
    \mathcal{A}(\ztarget,\epsilon)
    =
    \left\{
        \Kmask\in\pmspace^{k}:
        d\!\left(\propmap(\forward(\Kmask)),\ztarget\right)\leq\epsilon
    \right\}.
    \label{eq:app-acceptable-set}
\end{equation}
For multi-objective design with objectives $f_1,\ldots,f_m$, one may solve a
Pareto problem
\begin{equation}
    \min_{\Kmask\in\pmspace^{k}}
    [f_1(\Kmask),\ldots,f_m(\Kmask)]
\end{equation}
or a scalarized objective
\begin{equation}
    \Kmask^\star
    =
    \operatorname*{arg\,min}_{\Kmask\in\pmspace^{k}}
    \sum_{j=1}^{m}w_j f_j(\Kmask).
    \label{eq:app-scalarized-objective}
\end{equation}
The tag-conditioned benchmark can be viewed as a discrete, oracle-verifiable
surrogate for such multi-objective specifications.

\subsection{Physics-Oracle Data Generation}
\label{app:datagen-algs}

\Cref{alg:threshold-calibration,alg:dataset-construction} specify the two
routines behind the released datasets: per-resolution threshold calibration to a
fixed random-mask firing rate $\rho$, and the rejection-sampling construction
that fills the single- and two-tag buckets under the collection gate of
\Cref{sec:method}.

\setcounter{algorithm}{0}
\begin{algorithm}[H]
\caption{Threshold calibration at resolution $R$}
\label{alg:threshold-calibration}
\begin{algorithmic}[1]
\Require Resolution $R$; target firing rate $\rho$; number of calibration masks $n$
\Ensure Thresholds $\vartheta$
\State Draw $n$ random masks $\bm{m}^{(i)} \sim \mathrm{Uniform}(\pmspace^{N})$
\State Run the physics oracle at resolution $R$ for each mask
\State Collect statistics $\{c^{(i)},s_{\mathrm{ring}}^{(i)},s_{\mathrm{focus}}^{(i)},s_{\mathrm{bright}}^{(i)},s_{\mathrm{uni}}^{(i)}\}_{i=1}^{n}$
\State $\vartheta_{\mathrm{peak}} \gets \mathrm{percentile}(\{c\},100(1-\rho))$
\State $\vartheta_{\mathrm{dark}} \gets \mathrm{percentile}(\{c\},100\rho)$
\State $\vartheta_{\mathrm{ring}} \gets \mathrm{percentile}(\{s_{\mathrm{ring}}\},100(1-\rho))$
\State $\vartheta_{\mathrm{focus}} \gets \mathrm{percentile}(\{s_{\mathrm{focus}}\},100(1-\rho))$
\State $\vartheta_{\mathrm{bright}} \gets \mathrm{percentile}(\{s_{\mathrm{bright}}\},100(1-\rho))$
\State $\vartheta_{\mathrm{uniform}} \gets \mathrm{percentile}(\{s_{\mathrm{uni}}\},100\rho)$
\State \Return $\vartheta$
\end{algorithmic}
\end{algorithm}

\begin{algorithm}[H]
\caption{Dataset construction at resolution $R$}
\label{alg:dataset-construction}
\begin{algorithmic}[1]
\Require Resolution $R$; thresholds $\vartheta$; target size $M$; per-combination cap $\kappa$; validity gate $\gamma$; feasible training combinations $\mathcal{C}_{\mathrm{train}}$
\Ensure Dataset $\mathcal{D}=\{(\maskbits,\tagvec)\}$ with $\maskbits\in\zerone^{N}$
\State $\mathcal{D}\gets\varnothing$; $\mathrm{cnt}[\cdot]\gets0$
\While{$|\mathcal{D}|<M$}
    \State Draw a batch of masks $\bm{m}\sim\mathrm{Uniform}(\pmspace^{N})$
    \State Compute $\tagvec\gets\Tag(\bm{m};R,\vartheta)$ and $r\gets\rate(\bm{m};R)$
    \For{each mask in the batch}
        \If{$r>\gamma$ \textbf{and} $1\leq\lVert\tagvec\rVert_{1}\leq2$ \textbf{and} $\tagvec\in\mathcal{C}_{\mathrm{train}}$ \textbf{and} $\mathrm{cnt}[\tagvec]<\kappa$}
            \State $\mathcal{D}\gets\mathcal{D}\cup\{((\bm{m}+\bm{1})/2,\tagvec)\}$
            \State $\mathrm{cnt}[\tagvec]\gets\mathrm{cnt}[\tagvec]+1$
        \EndIf
    \EndFor
\EndWhile
\State \Return $\mathcal{D}$
\end{algorithmic}
\end{algorithm}

\subsection{Discrete Diffusion Baseline}
\label{app:d3pm-algs}

\Cref{alg:d3pm-training,alg:d3pm-sampling,alg:first-hit-evaluation} give the
conditional binary D3PM used in the benchmark: training with classifier-free
guidance dropout, guided ancestral sampling, and the shared first-hit evaluation
loop that verifies every proposal against the oracle.

\begin{algorithm}[H]
\caption{Training the conditional binary D3PM}
\label{alg:d3pm-training}
\begin{algorithmic}[1]
\Require Dataset $\mathcal{D}=\{(\maskbits^{(i)},\tagvec^{(i)})\}$; steps $T$; schedule $\{\bar{\alpha}_{t}\}$; classifier-free-guidance (CFG) dropout $p_{\mathrm{uncond}}$; batch size $B$; epochs $E$; learning rate $\eta$
\Ensure Parameters $\phi$ of $f_{\phi}(\maskbits_t,t,\tagvec)$
\State Initialize $\phi$
\State $\mathcal{S}\gets\textup{WeightedRandomSampler}(\mathcal{D})$ \Comment{upweight rare tags}
\For{epoch $=1,\ldots,E$}
    \For{minibatch $\{(\maskbits,\tagvec)\}\sim\mathcal{S}$}
        \State Sample $t\sim\mathrm{Uniform}\{0,\ldots,T-1\}$
        \State Sample $\mathrm{flip}\sim\mathrm{Bernoulli}(1-\bar{\alpha}_{t})$
        \State $\maskbits_t\gets\maskbits\oplus\mathrm{flip}$
        \For{each sample $b$}
            \State With probability $p_{\mathrm{uncond}}$, set $\tagvec_b\gets\bm{0}$
        \EndFor
        \State $\bm{\ell}\gets f_{\phi}(2\maskbits_t-\bm{1},t,\tagvec)$
        \State $\mathcal{L}\gets\mathrm{BCEWithLogits}(\bm{\ell},\maskbits)$
        \State Update $\phi$ using AdamW \cite{loshchilov2019decoupled} and clip $\lVert\nabla_{\phi}\mathcal{L}\rVert\leq1$
    \EndFor
    \State Update $\eta$ using linear warmup followed by cosine decay
\EndFor
\State \Return $\phi$
\end{algorithmic}
\end{algorithm}

\begin{algorithm}[H]
\caption{Conditional sampling with classifier-free guidance \cite{ho2022classifier}}
\label{alg:d3pm-sampling}
\begin{algorithmic}[1]
\Require Target tags $\tagvec^{\star}$; guidance scale $w$; number of inference steps $M\leq T$
\Ensure Generated mask $\maskbits\in\zerone^{N}$
\State $\tau\gets$ evenly spaced descending subsequence of $\{T-1,\ldots,0\}$ with $|\tau|=M$ and final element $0$
\State $\maskbits\sim\mathrm{Uniform}(\zerone^{N})$
\For{$j=1,\ldots,M$}
    \State $t\gets\tau_j$
    \State $\bm{\ell}_{c}\gets f_{\phi}(2\maskbits-\bm{1},t,\tagvec^{\star})$
    \State $\bm{\ell}_{\varnothing}\gets f_{\phi}(2\maskbits-\bm{1},t,\bm{0})$
    \State $\bm{\ell}\gets\bm{\ell}_{\varnothing}+w(\bm{\ell}_{c}-\bm{\ell}_{\varnothing})$
    \State $p\gets\sigma(\bm{\ell})$
    \If{$t=0$}
        \State $\maskbits\gets\mathbb{1}[p>0.5]$
    \Else
        \State $t'\gets\tau_{j+1}$
        \State Sample $\maskbits\sim q(\maskbits_{t'}\mid\maskbits_t,\widehat{\maskbits}_0=p)$ using $\bar{\alpha}_{t'}$
    \EndIf
\EndFor
\State \Return $\maskbits$
\end{algorithmic}
\end{algorithm}

\begin{algorithm}[H]
\caption{First-hit evaluation with shared oracle verification}
\label{alg:first-hit-evaluation}
\begin{algorithmic}[1]
\Require Target tags $\tagvec^{\star}$; resolution $R$; thresholds $\vartheta$; method $\mathcal{M}$; time budget $B_{\mathrm{time}}$; oracle-call budget $B_{\mathrm{oracle}}$
\Ensure First-hit time, oracle calls, and success indicator
\State $t_{0}\gets\mathrm{now}()$; $q\gets0$
\While{$\mathrm{now}()-t_{0}<B_{\mathrm{time}}$ \textbf{and} $q<B_{\mathrm{oracle}}$}
    \State Generate a candidate batch $\{\bm{m}_{b}\}$ using method $\mathcal{M}$
    \For{each candidate $\bm{m}_{b}$}
        \State $\tagvec_{b}\gets\Tag(\bm{m}_{b};R,\vartheta)$; $q\gets q+1$
        \If{$\tagvec_{b}\supseteq\tagvec^{\star}$}
            \State \Return $(\mathrm{now}()-t_{0}, q, \mathrm{success})$
        \EndIf
        \If{$q\geq B_{\mathrm{oracle}}$}
            \State \textbf{break}
        \EndIf
    \EndFor
\EndWhile
\State \Return $(B_{\mathrm{time}}, q, \mathrm{censored})$
\end{algorithmic}
\end{algorithm}

\section{Artifact Documentation Details}
\label{app:artifact-details}

This appendix gives the longer artifact checklist that supports the concise
release statement in the main paper. The complete code and data release is
publicly available at \url{https://github.com/chaoleiyv/doe_mask_bench}. The release specification includes the
angular-spectrum propagation implementation, mask rasterization routines, radial-profile
extraction, threshold calibration, data collection, split construction, and
first-hit evaluation scripts. The package is organized by role: oracle code,
mask-tag data, manifests, schemas, baseline configs, result logs, score reports,
and validation scripts have separate entry points. Each script exposes the
random seed, simulation resolution $R$, target firing rate $\rho$, validity gate
$\gamma$, and per-combination cap $\kappa$ as explicit configuration fields. The
release includes a minimal verification command that recomputes labels for a
small sample of masks and checks them against stored tags.

The release specification also includes collection ledgers with sampled-mask
counts, accepted counts, rejection reasons, seed ranges, and per-target cap
usage. These ledgers make the rejection process auditable without requiring
every rejected mask to be distributed.

The minimal validation workflow has three stages: an environment check that
reports dependency versions, an oracle smoke test that relabels fixed masks, and
a score replay that rebuilds aggregate metrics from stored logs. Each stage
emits machine-readable pass/fail status, observed hashes, and tolerance metadata
so reviewers can distinguish setup errors from oracle or scoring drift.

\begin{table}[tbp]
\centering
\caption{Record-level schema for each released DOE mask example.}
\label{tab:record-schema}
\begin{tabular}{@{}p{0.28\linewidth}p{0.62\linewidth}@{}}
\toprule
Field & Required content \\
\midrule
Mask bits &
Binary vector $\maskbits\in\zerone^N$ and the corresponding mask convention. \\
Tag vector &
Multi-hot labels for \otag{peak}, \otag{dark}, \otag{ring}, \otag{focus},
\otag{bright}, and \otag{uniform}. \\
Signed margins &
Distance from each calibrated threshold, with sign indicating pass or fail. \\
Derived statistics &
Continuous oracle features used to form tags, such as radial contrast, ring
score, focus score, brightness score, and uniformity score. \\
Resolution and oracle &
Simulation resolution $R$, oracle version, propagation settings, and
threshold-calibration identifier. \\
Split metadata &
Train, validation, interpolation-test, extrapolation-test, or development split
identifier. \\
Target metadata &
Target-combination identifier, allowed-tag count, and feasibility status under
the released oracle. \\
Sampling metadata &
Random seed, sampling batch, validity statistic $\rate(\bm{m};R)$, and rejection
or acceptance reason. \\
\bottomrule
\end{tabular}
\end{table}

Record identifiers are immutable within a scored release. Split membership is
defined by split manifests rather than directory layout or file names, so records
can be reserialized without changing train, validation, interpolation-test, or
extrapolation-test assignments.

\begin{table}[tbp]
\centering
\caption{Target-manifest schema for scored benchmark queries.}
\label{tab:target-manifest-schema}
\begin{tabular}{@{}p{0.28\linewidth}p{0.62\linewidth}@{}}
\toprule
Field & Required content \\
\midrule
Target identity &
Target identifier, tag vector $\tagvec^\star$, tag count, and regime
designation. \\
Oracle context &
Resolution $R$, threshold-calibration identifier, oracle version, and numerical
tolerances. \\
Support status &
Verified support count or reachability flag under the declared oracle pool, with
zero-support targets marked as unscored. \\
Difficulty metadata &
Calibration frequency, random-search hit estimate when available, signed-margin
summary, and rarity bin. \\
Evaluation budget &
Oracle-call budget, wall-clock budget, seed list, censoring rule, and primary
metric group. \\
Split relation &
Whether the target is training-supported, validation-supported,
interpolation-test, extrapolation-test, or excluded from scoring. \\
\bottomrule
\end{tabular}
\end{table}

\begin{table}[tbp]
\centering
\caption{Result-log schema for a benchmark run.}
\label{tab:result-log-schema}
\begin{tabular}{@{}p{0.28\linewidth}p{0.62\linewidth}@{}}
\toprule
Field & Required content \\
\midrule
Run identity &
Method name, benchmark and log-schema versions, target identifier, resolution
$R$, seed, and hardware summary. \\
Budget record &
Wall-clock limit, oracle-call limit, training-data version, and allowed external
resources. \\
Candidate stream &
Ordered candidate identifiers, optional scores, mask hashes, exact-match flags,
invalid-proposal flags, proposal timestamps, and duplicate count. \\
Verification record &
Verified tag vector, signed margins, oracle-call index, verification time, and
success indicator for each evaluated candidate. \\
Final outcome &
First-hit time, first-hit oracle count, censoring status, selected mask, and
failure reason when no hit is found. \\
\bottomrule
\end{tabular}
\end{table}

Mask hashes are computed from a canonical bit-vector serialization in the
released mask convention, after validating length and binary alphabet. This
makes duplicate, exact-match, and nearest-neighbor audits independent of file
format or compression.
Duplicate proposals remain in the candidate stream; if an implementation uses
an oracle cache to avoid recomputation, the log records the cache hit and the
oracle-call accounting rule used for scoring.

Baseline configuration files are part of the scored artifact. They make the
comparison replayable by specifying how a method trains, tunes, proposes
candidates, and spends oracle calls.

\begin{table}[tbp]
\centering
\caption{Baseline-configuration schema required for replayable comparisons.}
\label{tab:baseline-config-schema}
\begin{tabular}{@{}p{0.28\linewidth}p{0.62\linewidth}@{}}
\toprule
Field & Required content \\
\midrule
Method identity &
Method family, implementation version, entry point, command invocation,
environment digest, and benchmark version. \\
Data access &
Training split, validation split, allowed targets, preprocessing, and any
external data or simulator use. \\
Training and tuning &
Hyperparameter grid or search rule, selected values, tuning metric, early
stopping rule, and random seeds. \\
Model artifacts &
Checkpoint identifier and checksum, or an explicit no-checkpoint statement,
with training-log path. \\
Proposal policy &
How candidates are generated, ranked, batched, deduplicated, and ordered before
oracle verification. \\
Budgets and compute &
Oracle-call budget, wall-clock budget, hardware, parallelism, memory, and
software environment. \\
Accounting policy &
Treatment of invalid masks, duplicate candidates, cached oracle calls, exact
training matches, and failed generations. \\
\bottomrule
\end{tabular}
\end{table}

For stochastic or parallel methods, a replayable run records all random seeds,
software versions, hardware class, batching policy, and any nondeterministic
operators. If exact bitwise replay is not available, the artifact reports the
deterministic components that are fixed and the repeated-run protocol used for
scored uncertainty. Batched or parallel verification records both elapsed
wall-clock time and the per-candidate oracle-call sequence so that parallelism
does not obscure simulator usage.

The released artifact includes a small quality-control suite that can be run
before full benchmark execution. These checks are not baselines; they validate
that labels, splits, logs, and scoring behavior match the benchmark contract.

\begin{table}[tbp]
\centering
\caption{Artifact quality-control checks included with the benchmark release.}
\label{tab:quality-control}
\begin{tabular}{@{}p{0.30\linewidth}p{0.60\linewidth}@{}}
\toprule
Check & Failure mode it detects \\
\midrule
Oracle regression &
Stored masks are relabeled under the released oracle to detect dependency,
precision, or implementation drift. \\
Split integrity &
Mask hashes, calibration records, and held-out target combinations are checked
for leakage across train, validation, interpolation-test, and
extrapolation-test manifests. \\
Threshold-band audit &
Examples near each calibrated threshold are flagged so borderline labels are
not mistaken for robust positives or negatives. \\
Shuffled-label control &
Conditioned methods are evaluated with permuted target labels; strong scores
indicate leakage, retrieval, or target-independent proposal bias. \\
Duplicate and retrieval audit &
Candidate streams are checked for duplicate masks, exact training matches, and
nearest-neighbor distances to distinguish generation from memorization. \\
Cross-resolution relabeling &
Selected masks are recomputed at neighboring resolutions to measure whether
coarse labels transfer to higher-resolution verification. \\
Score replay &
Aggregate tables are recomputed from per-target logs to detect edited streams,
incorrect censoring, or inconsistent oracle-call accounting. \\
\bottomrule
\end{tabular}
\end{table}

For each dataset variant, the documentation reports the simulation resolution,
calibration-mask count, thresholds, firing rate $\rho$, validity gate $\gamma$,
cap $\kappa$, retained-mask count, split sizes, tag frequencies,
tag-combination counts, rejection rates, and excluded or unreachable targets.
These quantities define the statistical character of the benchmark and help
users distinguish hard targets from implementation failures or sparsely sampled
label regions.

Result-log validation is part of scoring. A run is rejected if the benchmark
version does not match the scored release, the ordered candidate stream is
missing or edited after verification, oracle-call indices are inconsistent, mask
hashes do not match submitted candidates, required external-resource disclosures
are absent, or final aggregate scores cannot be recomputed from stored per-target
logs.

\paragraph{Proposal accounting.}
Primary metrics are computed from the submitted candidate order before any
post-processing. Invalid encodings are recorded as failed proposals and consume
proposal budget; valid candidates consume oracle budget when verified under the
declared accounting policy. Duplicate masks are not removed for scoring because
repeated proposals reflect method efficiency. Exact matches to released training
masks remain eligible for verification, but are flagged separately so reports can
distinguish retrieval, local reuse, and genuinely novel candidate discovery.

All manifests and logs are checked against versioned schemas before scoring.
Missing required fields, incompatible schema versions, noncanonical mask
encodings, and unknown fields that affect scoring are treated as validation
failures rather than silently ignored.

\paragraph{Aggregation and uncertainty.}
For method $a$, target $t$, and seed $s$, let $\tau_{a,t,s}$ be the first oracle
call at which a verified hit occurs, with $\tau_{a,t,s}=\infty$ when the run is
censored by the oracle-call or wall-clock budget. The budgeted success score is
\begin{equation}
    \mathrm{Success}(a)
    =
    \frac{1}{|\mathcal{Q}|}
    \sum_{(t,s)\in\mathcal{Q}}
    \mathbf{1}[\tau_{a,t,s}<\infty],
\end{equation}
where $\mathcal{Q}$ is the fixed set of target--seed queries. First-hit calls
and first-hit time are summarized over successful runs, while censored runs
remain visible through success, censoring, and success-versus-budget curves.
Primary comparisons are paired by target and seed; confidence intervals are
computed by bootstrap resampling target--seed pairs rather than by pooling all
candidates. Aggregate tables must be accompanied by per-target or per-regime
breakdowns so that strong performance on common targets cannot hide failures on
rare or extrapolation targets.

\paragraph{Ranking convention.}
Closed-data entries are ordered first by budgeted success, then by first-hit
oracle calls among successful runs, and then by wall-clock time with hardware
reported. Differences whose paired intervals overlap are reported as ties or
inconclusive rather than forced into a single rank.

\paragraph{Leaderboard and public-target use.}
If the benchmark maintains a public leaderboard, public targets are intended for
debugging the submission pipeline rather than repeated method selection. Each
submission must disclose prior probes of public targets, oracle calls used before
final evaluation, and whether generated candidates were retained across
submissions. Private or held-back targets may be used for final scoring, and the
release reports only aggregate private results unless a scored version is
retired. Resubmissions that change training data, tuning rules, or external
resources are treated as new method entries rather than updates to an existing
run.

The scored benchmark is defined by a compact contract that separates immutable
evaluation state from method-specific choices. This contract is useful both for
review-time artifact checks and for later leaderboard maintenance.

\begin{table}[tbp]
\centering
\caption{Scored benchmark contract. Entries in the left column are fixed for a
given scored release; method submissions may vary only in the right-column
choices.}
\label{tab:benchmark-contract}
\begin{tabular}{@{}p{0.34\linewidth}p{0.56\linewidth}@{}}
\toprule
Fixed benchmark component & Allowed method-side choice \\
\midrule
Oracle implementation, numerical tolerances, and propagation settings &
None for closed-data scoring; open-method runs may disclose additional
simulators but are ranked separately. \\
Calibration masks, firing rate $\rho$, thresholds $\vartheta$, validity gate
$\gamma$, and tag definitions &
None; changing these fields creates a new benchmark variant. \\
Train, validation, interpolation-test, and extrapolation-test manifests &
Training procedure, model class, optimizer, and tuning rule, using only the
allowed manifests for closed-data runs. \\
Evaluation target list, resolution, wall-clock budget, and oracle-call budget &
Candidate-generation policy, candidate ordering, optional internal scores, and
early stopping before budget exhaustion. \\
Success rule, censoring rule, duplicate accounting, exact-match checks, and
nearest-neighbor retrieval diagnostics &
No post hoc filtering; invalid proposals, duplicates, and rejected candidates
remain in the submitted stream. \\
Required log schema, mask hashing rule, benchmark version, and aggregation
script &
Hardware and implementation details, provided they are disclosed and the stored
logs reproduce the reported scores. \\
\bottomrule
\end{tabular}
\end{table}

The documentation also describes the optical assumptions behind the simulator,
including scalar diffraction, radial symmetry of the ring-mask parameterization,
illumination model, boundary conventions, and resolution scaling of radial
regions. These assumptions are part of the benchmark contract: they define what
the labels mean and where the dataset should not be overread as a
fabricated-device measurement.
The oracle contract also records numerical conventions such as floating-point
precision, FFT normalization, padding or cropping, coordinate origin, physical
units, and absolute or relative tolerances.

The artifact-availability statement identifies the review URL, expected archive
or DOI, license, repository commit, benchmark version, released components,
approximate storage size, expected smoke-test runtime, and any temporarily
withheld files. It also states whether access is anonymous, whether accounts are
required, and how reviewers can run the minimal validation workflow without
contacting the authors.

The release includes citation and reuse metadata. A citation file names both the
paper and the exact benchmark artifact version; result tables cite the benchmark
version, oracle version, and target manifest used for scoring. If code, masks,
generated candidates, and logs require different reuse terms, the release states
those licenses separately. Derived datasets or new leaderboard entries declare
whether they reuse the original oracle and scored targets or define a new
compatible variant.

\begin{table}[tbp]
\centering
\caption{Release-manifest schema for artifact components.}
\label{tab:release-manifest-schema}
\begin{tabular}{@{}p{0.28\linewidth}p{0.62\linewidth}@{}}
\toprule
Field & Required content \\
\midrule
Component identity &
Component name, path, type, benchmark version, and semantic role. \\
Integrity metadata &
Checksum, file size, creation command, source commit, and dependency lockfile. \\
Compatibility &
Oracle version, target manifest, split manifest, schema version, and supported
benchmark variants. \\
Access and license &
Review access status, archive location, license, and any redistribution limits. \\
Validation hook &
Smoke-test command, expected runtime, expected output hash, and failure-contact
channel. \\
\bottomrule
\end{tabular}
\end{table}

\begin{table}[tbp]
\centering
\caption{Benchmark-card fields for each DOE dataset variant.}
\label{tab:benchmark-card}
\begin{tabular}{@{}p{0.28\linewidth}p{0.62\linewidth}@{}}
\toprule
Field & Required content \\
\midrule
Optical scope &
DOE parameterization, optical-chip setting, illumination model, propagation
assumptions, and intended use. \\
Data schema &
Mask encoding, tag vector, signed margins, resolution, seeds, split identifiers,
and stored metadata. \\
Label calibration &
Calibration-mask count, firing rate $\rho$, thresholds $\vartheta$, validity
gate $\gamma$, and excluded target combinations. \\
Data coverage &
Sampling distribution, target coverage, margins, validity statistics,
duplicate rate, threshold-band counts, cross-resolution relabeling agreement,
and unreachable targets. \\
Tasks and splits &
Training, validation, interpolation-test, and extrapolation-test target lists,
including held-out combinations. \\
Evaluation contract &
Verification oracle, success rule, numerical tolerances, budgets, censoring
rule, and primary metrics. \\
Artifact access &
Artifact statement, review link, archive or DOI, version, checksum, license,
code entry points, and issue-reporting mechanism. \\
Governance &
Scored version, compatible variants, changelog, errata policy, and deprecation
status. \\
Limitations &
Simulator assumptions, known leakage risks, unsupported physical regimes, and
ethical or dual-use considerations. \\
\bottomrule
\end{tabular}
\end{table}

The benchmark separates immutable evaluation protocols from extensible
dataset variants. Each public release assigns a version to the oracle
implementation, threshold-calibration procedure, split manifests, and baseline
configuration files. Results cite the exact benchmark version used for
evaluation. If future releases add resolutions, target tags, mask
parameterizations, or simulator backends, they are released as new benchmark
variants rather than silently modifying the original test targets. Bug fixes are
accompanied by a changelog, regression tests on stored masks, and a statement of
whether any labels, splits, or baseline scores changed. Deprecated variants
remain archived so prior results can be audited.

Issue reports are triaged into documentation, environment, oracle, label, split,
scoring, and baseline categories. Documentation and environment fixes may be
patched within a scored version if checksums for scored data, target manifests,
and logs are unchanged. Oracle, label, split, or scoring fixes create an erratum
and either a corrected variant or a new scored version. Leaderboard entries
affected by a scoring change are marked with the version used rather than
silently overwritten.

\section{Experimental Details}
\label{app:exp-details}

This appendix collects the setup and diagnostic details deferred from
\Cref{sec:experiments}: the feasibility probe behind the dataset release, the
architectures and training settings of the learned methods, the search-baseline
configurations, the margin and diversity metrics, the guidance sweep, the
evaluation protocol (seeds, budgets, aggregation), and the data-generation and
split parameters.

\subsection{Feasibility Probe and Calibration}
\label{app:exp-probe}

At each resolution, thresholds are calibrated to a $\rho=1\%$ single-tag firing
rate under random masks (\Cref{alg:threshold-calibration}). A separate
$4\times10^{5}$ mask probe then estimates single-tag rates and all $15$ pairwise
co-occurrence rates. After calibration the six single-tag rates fall within
$0.95$--$1.04\%$. Six pairs never co-occur in the probe---the three designed
opposing pairs \otag{peak}+\otag{dark}, \otag{ring}+\otag{focus}, and
\otag{bright}+\otag{uniform}, plus three further physically incompatible
pairs---and are marked unscored; all three-tag combinations fall below
reachability at $\rho=1\%$ and are likewise unscored. The nine feasible two-tag
combinations span nearly two orders of magnitude in base rate, from
\otag{peak}+\otag{bright} ($\approx0.60\%$) to \otag{focus}+\otag{bright}
($\approx0.011\%$). Re-verifying the released $R{=}500$ records with the oracle
confirms the generalization-split premise: among the $180{,}000$ single-tag
records, $511$ masks satisfy \otag{peak}+\otag{focus} and $524$ satisfy
\otag{ring}+\otag{uniform} under single-tag labels, whereas zero masks satisfy
either hard combination.

\subsection{Compared Methods: Architectures and Training}
\label{app:exp-methods}

All learned methods share the training records, calibrated thresholds, and
verification oracle at each resolution; one model per method is trained per
resolution (12 models total). The mask is a $320$-bit $\pm1$ vector and the
condition is the $6$-dim multi-hot tag vector.
\Cref{tab:arch} and \Cref{tab:train} give the architectures and training
settings; the search baselines are in \Cref{app:exp-baselines}.

\begin{table}[tbp]
\caption{Generator architectures. The two MLP generators inject the tag through
an additive learned embedding; the two transformer generators (a diffusion-transformer (DiT)-style
backbone, identical for D3PM and Flow) concatenate the multi-hot tag to every
bit token. cVAE/cGAN use SiLU MLPs; the cGAN discriminator is a
projection discriminator with spectral normalization.}
\label{tab:arch}
\small
\begin{tabular}{@{}lll@{}}
\toprule
Method & Backbone & Conditioning \\
\midrule
cVAE & MLP enc/dec, hidden $512$, $z\in\mathbb{R}^{64}$ & additive tag emb.\ (dim $32$) \\
cGAN & MLP gen.\ hidden $512$, $z\in\mathbb{R}^{64}$; & additive (gen.); \\
     & spectral-norm proj.\ disc. & projection (disc.) \\
D3PM & Transformer, hidden $384$, $8$ blocks, & multi-hot concat.\ \\
     & $8$ heads, MLP ratio $4$ ($\approx14$M) & to every bit token \\
Flow & \emph{same} transformer backbone & multi-hot concat. \\
\bottomrule
\end{tabular}
\end{table}

\begin{table*}[t]
\centering
\caption{Training settings. All use BCE on the (predicted) clean bits; cVAE adds
a KL term. $T$ is the number of discrete diffusion steps; $p_{\mathrm{uncond}}$
is the classifier-free-guidance conditioning-dropout rate. Values are the
released defaults, identical across resolutions.}
\label{tab:train}
\small
\setlength{\tabcolsep}{3.8pt}
\begin{tabular}{@{}llllll@{}}
\toprule
Method & Optimizer & lr & Batch & Epochs & Notes \\
\midrule
cVAE & AdamW & $1\!\times\!10^{-3}$ & $512$ & $150$ & $\beta_{\mathrm{KL}}{=}0.5$, warmup $30$ \\
cGAN & Adam & $2\!\times\!10^{-4}$ & $512$ & $200$ & $(\beta_1,\beta_2){=}(0.5,0.999)$; \\
     &      &        &       &       & label smooth $0.9$; straight-through Bernoulli \\
D3PM & AdamW & $2\!\times\!10^{-4}$ & $256$ & $200$ & $T{=}100$, $\bar\alpha$ lin.\ $1{-}10^{-4}{\to}0.5$; \\
     &       &        &       &       & warmup $10$+cosine; clip $1.0$; $p_{\mathrm{uncond}}{=}0.1$ \\
Flow & AdamW & $4\!\times\!10^{-4}$ & $512$ & $200$ & absorbing-state; EMA $0.999$; $p_{\mathrm{uncond}}{=}0.1$ \\
\bottomrule
\end{tabular}
\end{table*}

All AdamW runs use weight decay $10^{-4}$. \textbf{Sampling.} cVAE/cGAN draw one
conditional forward pass; D3PM and Flow use classifier-free guidance
$\bm{\ell}=\bm{\ell}_{\varnothing}+w(\bm{\ell}_{c}-\bm{\ell}_{\varnothing})$ with
the frozen setting $w{=}2$, $50$ steps (\Cref{alg:d3pm-sampling}). D3PM starts
from uniform random bits and runs ancestral binary posterior sampling; Flow
starts from the all-mask state and unmasks progressively.

\subsection{Margin and Diversity Diagnostics}
\label{app:exp-margins}

\Cref{tab:margins} reports the signed-margin and Hamming-diversity metrics on
the same models and targets as Experiment~1, and underlies the tradeoff
summarized in \Cref{sec:exp1}. The MLP generators clear the requested thresholds
by wide margins (on single tags their hits exceed the threshold by
$\approx94\%$ of its magnitude on median) at slightly reduced diversity, with
the cGAN concentrating most on held-out targets ($0.40$--$0.45$). D3PM and Flow
retain essentially maximal diversity ($\approx0.50$, indistinguishable from
independent random bits) but their hits sit close to the threshold (margins
$0.04$--$0.17$): they satisfy targets marginally rather than robustly. Margins
also shrink for every method from in-distribution to held-out classes, so
threshold robustness degrades alongside recall. The degenerate case on
\otag{dark}+\otag{uniform}---D3PM's diversity collapsing to $0.10$ at zero
recall---is a mode-collapse-under-impossible-condition signature that the
diversity metric detects and recall alone would miss.

\begin{table*}[t]
\centering
\caption{Threshold-margin and diversity diagnostics at $R{=}500$ ($n=512$
samples per target, same protocol as \Cref{tab:exp1}). Margin is the median,
over verified hits, of the minimum relative signed margin across requested tags
(criterion value beyond threshold, divided by $|\vartheta|$; larger is more
robust), averaged over the targets of each class. Diversity is the mean pairwise
Hamming distance fraction among all generated masks (independent random bits
give $0.5$); duplicates are $\le1.4\%$ everywhere.}
\label{tab:margins}
\small
\setlength{\tabcolsep}{4.5pt}
\begin{tabular}{lrrrrcrrrr}
\toprule
 & \multicolumn{4}{c}{Relative margin} & & \multicolumn{4}{c}{Hamming diversity} \\
\cmidrule{2-5}\cmidrule{7-10}
Class & cGAN & cVAE & D3PM & Flow & & cGAN & cVAE & D3PM & Flow \\
\midrule
single  & 0.94 & 0.94 & 0.17 & 0.17 & & 0.48 & 0.49 & 0.50 & 0.50 \\
in-dist & 0.52 & 0.50 & 0.09 & 0.09 & & 0.45 & 0.49 & 0.50 & 0.50 \\
soft    & 0.07 & 0.28 & 0.11 & 0.08 & & 0.44 & 0.46 & 0.50 & 0.50 \\
hard    & 0.17 & 0.33 & 0.04 & 0.05 & & 0.40 & 0.45 & 0.30 & 0.50 \\
\bottomrule
\end{tabular}
\end{table*}

\subsection{Guidance-Strength Sweep}
\label{app:exp-guidance}

Guidance for D3PM and Flow is tuned on training-supported validation targets
(single tags and labeled two-tag combinations) at $R{=}500$, never on held-out
targets. Mean verified recall rises from $36.6\%$ to $50.4\%$ for D3PM and from
$33.8\%$ to $58.9\%$ for Flow when the guidance scale increases from $1$ to $2$
at 50 steps, while increasing steps from 50 to 100 changes results marginally;
larger scales degrade recall again. DOE mask generation thus prefers a moderate
guidance scale, far below common image-domain settings (e.g., $7.5$): labels are
thresholded physical events over coupled binary structures, and excessive
guidance pushes samples toward brittle patterns that fail oracle verification.
The full sweep grid is $\mathrm{gs}\in\{1,2,3,5\}\times\text{steps}\in\{10,50,100\}$
($n{=}1000$ samples per configuration), selected by single-tag mean recall; the
selected setting ($\mathrm{gs}=2$, 50 steps) is frozen for all evaluations.

\subsection{Search Baselines}
\label{app:exp-baselines}

Both search baselines share the oracle and budget of the learned methods.
\textbf{Random} draws i.i.d.\ uniform $\pm1$ masks (batch $100$).
\textbf{GA} uses population $100$, tournament selection ($k=3$), uniform
crossover (per-bit rate $0.5$, complementary children), per-bit flip mutation at
rate $1/N=1/320$, and no elitism (children replace the population). Its fitness
combines a dominant discrete term with a continuous tie-breaker,
\begin{equation}
\mathrm{fit}(\bm m)=100\,\big|\{\tau\in\tagvec^{\star}:\text{satisfied}\}\big|
 + \sum_{\tau\in\tagvec^{\star}}\mathrm{clip}\big(m^{\mathrm{raw}}_\tau,-10,0\big),
\end{equation}
where $m^{\mathrm{raw}}_\tau=q_\tau-\vartheta_\tau$ is the raw signed criterion
(\Cref{app:tag-stats}); the clip keeps only the shortfall of unsatisfied tags, so
the search first maximizes the number of satisfied tags and then reduces the
remaining margin deficit. The GA runs until a verified hit or the shared budget
is exhausted (no fixed generation count).

\subsection{Evaluation Protocol}
\label{app:exp-protocol}

\textbf{Experiment~1 (recall).} Each generator draws $n{=}2000$ samples per
target; verified joint recall is the fraction whose oracle tags contain all
requested tags (no deduplication). cVAE/cGAN use a single conditional pass;
D3PM/Flow use the frozen $w{=}2$, $50$ steps.

\textbf{Experiment~2 (first hit).} We report the device-independent count of
oracle calls to the first verified hit under a shared budget of $8000$ calls
(generator batch $16$, GA population $100$, random batch $100$). Each candidate
is one oracle call; on a batch hit only the proposals up to and including the hit
are charged. Per-target seeds are $\mathrm{seed}_0=|\mathrm{hash}(\text{target})|\bmod10^{5}$
with per-trial seed $\mathrm{seed}_0+1000\,t+1$. Generators are summarized by the
mean over $10$ trials, GA and Random by the median over $3$; a run that exhausts
the budget without a hit is censored. Wall-clock time is reconstructed as
oracle calls $\times$ the measured per-call CPU cost (\Cref{tab:dataset}:
$30/131/2488$\,ms at $R{=}500/1000/4000$), so first-hit \emph{calls} are
hardware-independent and only the reconstructed \emph{time} depends on the oracle
machine.

\textbf{Margins and diversity} (\Cref{tab:margins}) use $n{=}512$ samples per
target; the relative margin normalizes each criterion by $|\vartheta|$ and takes
the weakest requested tag (median over hits), Hamming diversity is the mean
pairwise differing-bit fraction (computed on up to $512$ masks in $\pm1$ space),
and the duplicate rate is $1-\text{unique}/n$ over exact mask matches.

\subsection{Full Per-Target Result Tables}
\label{app:full-tables}

This section reports the per-target results underlying the summaries in
\Cref{sec:experiments}: \Cref{tab:exp1} gives the Experiment~1 verified joint
recall across all target classes, and \Cref{tab:firsthit} gives the Experiment~2
oracle calls to first verified hit at every resolution.

\begin{table}[H]
\centering
\caption{Experiment 1 ($R{=}500$): verified joint recall (\%) with $n=2000$
samples per target. Base is the probe-estimated random-mask rate. Soft targets
were never labeled but are physically present in training; hard targets are
physically absent.}
\label{tab:exp1}
\footnotesize
\resizebox{\columnwidth}{!}{%
\begin{tabular}{llrrrrr}
\toprule
Class & Target & Base(\%) & cGAN & cVAE & D3PM & Flow \\
\midrule
\multirow{6}{*}{single}
 & \otag{peak}    & 1.03 & 100.0 & 99.9 & 84.5 & 94.9 \\
 & \otag{dark}    & 0.99 & 26.2  & 2.5  & 11.6 & 53.1 \\
 & \otag{ring}    & 1.01 & 90.7  & 71.7 & 38.3 & 43.6 \\
 & \otag{focus}   & 1.00 & 100.0 & 98.3 & 75.8 & 87.9 \\
 & \otag{bright}  & 0.99 & 100.0 & 99.9 & 67.0 & 80.7 \\
 & \otag{uniform} & 1.01 & 47.3  & 8.9  & 16.3 & 23.5 \\
\midrule
\multirow{2}{*}{in-dist}
 & \otag{peak}+\otag{bright}  & 0.596 & 100.0 & 99.9 & 85.2 & 90.6 \\
 & \otag{focus}+\otag{bright} & 0.011 & 98.9  & 93.9 & 63.7 & 43.1 \\
\midrule
\multirow{2}{*}{soft}
 & \otag{peak}+\otag{focus}   & 0.020 & 75.1 & 95.6 & 60.0 & 50.2 \\
 & \otag{ring}+\otag{uniform} & 0.011 & 2.2  & 0.4  & 0.2  & 0.4  \\
\midrule
\multirow{2}{*}{hard}
 & \otag{dark}+\otag{focus}   & 0.025 & 23.4 & 12.6 & 0.6 & 2.6 \\
 & \otag{dark}+\otag{uniform} & 0.027 & 4.6  & 1.6  & 0.0 & 0.5 \\
\midrule
\multicolumn{2}{l}{Mean: single}  & & 77.4 & 63.5 & 48.9 & 63.9 \\
\multicolumn{2}{l}{Mean: in-dist} & & 99.5 & 96.9 & 74.4 & 66.9 \\
\multicolumn{2}{l}{Mean: soft}    & & \textbf{38.7} & \textbf{48.0} & \textbf{30.1} & \textbf{25.3} \\
\multicolumn{2}{l}{Mean: hard}    & & \textbf{14.0} & \textbf{7.1}  & \textbf{0.3}  & \textbf{1.5}  \\
\bottomrule
\end{tabular}}
\end{table}

\begin{table}[H]
\centering
\caption{Oracle calls to first verified hit on two-tag targets under an
identical protocol at every resolution (budget 8000 calls; generator batch 16,
$\mathrm{gs}=2$, 50 steps; GA population 100). Generators: means over 10 trials;
GA and Random: medians over 3. $\dagger$: all 10 trials exhausted the budget.}
\label{tab:firsthit}
\footnotesize
\setlength{\tabcolsep}{4.2pt}
\resizebox{\columnwidth}{!}{%
\begin{tabular}{llrrrrrr}
\toprule
Target & $R$ & cGAN & cVAE & D3PM & Flow & GA & Random \\
\midrule
\multirow{3}{*}{\otag{peak}+\otag{bright}}
 & 500  & 1.0 & 1.0 & 1.0 & 1.0 & 124 & 109 \\
 & 1000 & 1.0 & 1.0 & 1.0 & 1.2 & 109 & 122 \\
 & 4000 & 1.0 & 1.0 & 1.0 & 1.1 & 130 & 863 \\
\midrule
\multirow{3}{*}{\otag{focus}+\otag{bright}}
 & 500  & 1.0 & 1.0 & 1.9 & 4.0 & 385 & 4347 \\
 & 1000 & 1.0 & 1.0 & 1.3 & 1.8 & 706 & 1350 \\
 & 4000 & 2.2 & 2.5 & 7.4 & 32.7 & 537 & 884 \\
\midrule
\multirow{3}{*}{\otag{peak}+\otag{focus}}
 & 500  & 1.3 & 1.0 & 1.7 & 1.7 & 369 & 2515 \\
 & 1000 & 1.0 & 1.0 & 1.5 & 1.5 & 405 & 3470 \\
 & 4000 & 5.2 & 1.2 & 48.0 & 5.0 & 326 & 7005 \\
\midrule
\multirow{3}{*}{\otag{dark}+\otag{focus}}
 & 500  & 4.6 & 12.1 & 335.5 & 30.4 & 456 & 2305 \\
 & 1000 & 2.1 & 3.0 & 1.9 & 2.9 & 867 & 3812 \\
 & 4000 & 3.3 & 11.3 & $8000^\dagger$ & 271.8 & 960 & 3956 \\
\bottomrule
\end{tabular}}
\end{table}

\subsection{Data Generation and Splits}
\label{app:exp-datagen}

Records are collected by rejection sampling random $\pm1$ masks and assigning
each accepted mask greedily to the least-filled eligible bucket: single-tag
buckets cap at $30{,}000$ masks per tag and two-tag buckets at $10{,}000$ per
feasible combination. A pre-collection probe of $4\times10^{5}$ random masks
estimates single-tag rates and all $15$ pairwise co-occurrence rates; a combination
is collectible only if its co-occurrence rate is at least the feasibility floor
$10^{-4}$. Under-labeling is deliberate---a mask entering a single-tag bucket may
carry other tags---so soft held-out combinations are physically present in
training yet never jointly labeled, whereas \emph{hard} excluded combinations are
rejected outright (their satisfying masks never enter the corpus). Splits store
disjoint mask sets with the collection seed, held-out combination list, and
per-combination base rates recorded in the split manifest
(\Cref{app:artifact-details}). Training uses only the training split; every
claimed hit is checked by the shared released oracle. Hardware and per-run
wall-clock for training and the oracle-cost measurement are recorded in the
released baseline-config and quality-control logs (\Cref{tab:baseline-config-schema},
\Cref{tab:quality-control}).

%% file: main_arxiv.bbl

\begin{thebibliography}{46}


\ifx \showCODEN    \undefined \def \showCODEN     #1{\unskip}     \fi
\ifx \showISBNx    \undefined \def \showISBNx     #1{\unskip}     \fi
\ifx \showISBNxiii \undefined \def \showISBNxiii  #1{\unskip}     \fi
\ifx \showISSN     \undefined \def \showISSN      #1{\unskip}     \fi
\ifx \showLCCN     \undefined \def \showLCCN      #1{\unskip}     \fi
\ifx \shownote     \undefined \def \shownote      #1{#1}          \fi
\ifx \showarticletitle \undefined \def \showarticletitle #1{#1}   \fi
\ifx \showURL      \undefined \def \showURL       {\relax}        \fi
\providecommand\bibfield[2]{#2}
\providecommand\bibinfo[2]{#2}
\providecommand\natexlab[1]{#1}
\providecommand\showeprint[2][]{arXiv:#2}

\bibitem[Austin et~al\mbox{.}(2021)]%
        {austin2021structured}
\bibfield{author}{\bibinfo{person}{Jacob Austin}, \bibinfo{person}{Daniel~D. Johnson}, \bibinfo{person}{Jonathan Ho}, \bibinfo{person}{Daniel Tarlow}, {and} \bibinfo{person}{Rianne van~den Berg}.} \bibinfo{year}{2021}\natexlab{}.
\newblock \showarticletitle{Structured Denoising Diffusion Models in Discrete State-Spaces}. In \bibinfo{booktitle}{\emph{Advances in Neural Information Processing Systems}}, Vol.~\bibinfo{volume}{34}. \bibinfo{publisher}{Curran Associates, Inc.}, \bibinfo{address}{Red Hook, NY, USA}, \bibinfo{pages}{17981--17993}.
\newblock


\bibitem[Bender and Friedman(2018)]%
        {bender2018data}
\bibfield{author}{\bibinfo{person}{Emily~M. Bender} {and} \bibinfo{person}{Batya Friedman}.} \bibinfo{year}{2018}\natexlab{}.
\newblock \showarticletitle{Data Statements for Natural Language Processing: Toward Mitigating System Bias and Enabling Better Science}.
\newblock \bibinfo{journal}{\emph{Transactions of the Association for Computational Linguistics}}  \bibinfo{volume}{6} (\bibinfo{year}{2018}), \bibinfo{pages}{587--604}.
\newblock
\href{https://doi.org/10.1162/tacl_a_00041}{doi:\nolinkurl{10.1162/tacl_a_00041}}


\bibitem[Berry and Popescu(2006)]%
        {berry2006superoscillations}
\bibfield{author}{\bibinfo{person}{Michael~V. Berry} {and} \bibinfo{person}{Sandu Popescu}.} \bibinfo{year}{2006}\natexlab{}.
\newblock \showarticletitle{Evolution of quantum superoscillations and optical superresolution without evanescent waves}.
\newblock \bibinfo{journal}{\emph{Journal of Physics A: Mathematical and General}} \bibinfo{volume}{39}, \bibinfo{number}{22} (\bibinfo{year}{2006}), \bibinfo{pages}{6965--6977}.
\newblock
\href{https://doi.org/10.1088/0305-4470/39/22/011}{doi:\nolinkurl{10.1088/0305-4470/39/22/011}}


\bibitem[Chanussot et~al\mbox{.}(2021)]%
        {chanussot2021open}
\bibfield{author}{\bibinfo{person}{Lowik Chanussot}, \bibinfo{person}{Abhishek Das}, \bibinfo{person}{Siddharth Goyal}, \bibinfo{person}{Thibaut Lavril}, \bibinfo{person}{Muhammed Shuaibi}, \bibinfo{person}{Morgane Riviere}, \bibinfo{person}{Kevin Tran}, \bibinfo{person}{Javier Heras-Domingo}, \bibinfo{person}{Caleb Ho}, \bibinfo{person}{Weihua Hu}, \bibinfo{person}{Aini Palizhati}, \bibinfo{person}{Anuroop Sriram}, \bibinfo{person}{Brandon Wood}, \bibinfo{person}{Junwoong Yoon}, \bibinfo{person}{Devi Parikh}, \bibinfo{person}{C.~Lawrence Zitnick}, {and} \bibinfo{person}{Zachary Ulissi}.} \bibinfo{year}{2021}\natexlab{}.
\newblock \showarticletitle{The {Open Catalyst} 2020 ({OC20}) Dataset and Community Challenges}.
\newblock \bibinfo{journal}{\emph{ACS Catalysis}} \bibinfo{volume}{11}, \bibinfo{number}{10} (\bibinfo{year}{2021}), \bibinfo{pages}{6059--6072}.
\newblock
\href{https://doi.org/10.1021/acscatal.0c04525}{doi:\nolinkurl{10.1021/acscatal.0c04525}}


\bibitem[Chen et~al\mbox{.}(2019)]%
        {chen2019superoscillation}
\bibfield{author}{\bibinfo{person}{Gang Chen}, \bibinfo{person}{Zhong-Quan Wen}, {and} \bibinfo{person}{Cheng-Wei Qiu}.} \bibinfo{year}{2019}\natexlab{}.
\newblock \showarticletitle{Superoscillation: from physics to optical applications}.
\newblock \bibinfo{journal}{\emph{Light: Science \& Applications}}  \bibinfo{volume}{8} (\bibinfo{year}{2019}), \bibinfo{pages}{56}.
\newblock
\href{https://doi.org/10.1038/s41377-019-0163-9}{doi:\nolinkurl{10.1038/s41377-019-0163-9}}


\bibitem[Diao et~al\mbox{.}(2016)]%
        {diao2016controllable}
\bibfield{author}{\bibinfo{person}{Jinshuai Diao}, \bibinfo{person}{Weizheng Yuan}, \bibinfo{person}{Yiting Yu}, \bibinfo{person}{Yuncheng Zhu}, {and} \bibinfo{person}{Yan Wu}.} \bibinfo{year}{2016}\natexlab{}.
\newblock \showarticletitle{Controllable design of super-oscillatory planar lenses for sub-diffraction-limit optical needles}.
\newblock \bibinfo{journal}{\emph{Optics Express}} \bibinfo{volume}{24}, \bibinfo{number}{3} (\bibinfo{year}{2016}), \bibinfo{pages}{1924--1933}.
\newblock
\href{https://doi.org/10.1364/OE.24.001924}{doi:\nolinkurl{10.1364/OE.24.001924}}


\bibitem[Dunn et~al\mbox{.}(2020)]%
        {dunn2020benchmarking}
\bibfield{author}{\bibinfo{person}{Alexander Dunn}, \bibinfo{person}{Qi Wang}, \bibinfo{person}{Alex Ganose}, \bibinfo{person}{Daniel Dopp}, {and} \bibinfo{person}{Anubhav Jain}.} \bibinfo{year}{2020}\natexlab{}.
\newblock \showarticletitle{Benchmarking materials property prediction methods: the {Matbench} test set and {Automatminer} reference algorithm}.
\newblock \bibinfo{journal}{\emph{npj Computational Materials}}  \bibinfo{volume}{6} (\bibinfo{year}{2020}), \bibinfo{pages}{138}.
\newblock
\href{https://doi.org/10.1038/s41524-020-00406-3}{doi:\nolinkurl{10.1038/s41524-020-00406-3}}


\bibitem[Gebru et~al\mbox{.}(2021)]%
        {gebru2021datasheets}
\bibfield{author}{\bibinfo{person}{Timnit Gebru}, \bibinfo{person}{Jamie Morgenstern}, \bibinfo{person}{Briana Vecchione}, \bibinfo{person}{Jennifer~Wortman Vaughan}, \bibinfo{person}{Hanna Wallach}, \bibinfo{person}{Hal Daum{\'e}~III}, {and} \bibinfo{person}{Kate Crawford}.} \bibinfo{year}{2021}\natexlab{}.
\newblock \showarticletitle{Datasheets for Datasets}.
\newblock \bibinfo{journal}{\emph{Commun. ACM}} \bibinfo{volume}{64}, \bibinfo{number}{12} (\bibinfo{year}{2021}), \bibinfo{pages}{86--92}.
\newblock
\href{https://doi.org/10.1145/3458723}{doi:\nolinkurl{10.1145/3458723}}


\bibitem[Gerchberg and Saxton(1972)]%
        {gerchberg1972practical}
\bibfield{author}{\bibinfo{person}{Ralph~W. Gerchberg} {and} \bibinfo{person}{William~O. Saxton}.} \bibinfo{year}{1972}\natexlab{}.
\newblock \showarticletitle{A Practical Algorithm for the Determination of Phase from Image and Diffraction Plane Pictures}.
\newblock \bibinfo{journal}{\emph{Optik}} \bibinfo{volume}{35}, \bibinfo{number}{2} (\bibinfo{year}{1972}), \bibinfo{pages}{237--246}.
\newblock


\bibitem[Goldberg(1989)]%
        {goldberg1989genetic}
\bibfield{author}{\bibinfo{person}{David~E. Goldberg}.} \bibinfo{year}{1989}\natexlab{}.
\newblock \bibinfo{booktitle}{\emph{Genetic Algorithms in Search, Optimization, and Machine Learning}}.
\newblock \bibinfo{publisher}{Addison-Wesley}, \bibinfo{address}{Reading, MA, USA}.
\newblock


\bibitem[Goodfellow et~al\mbox{.}(2014)]%
        {goodfellow2014generative}
\bibfield{author}{\bibinfo{person}{Ian Goodfellow}, \bibinfo{person}{Jean Pouget-Abadie}, \bibinfo{person}{Mehdi Mirza}, \bibinfo{person}{Bing Xu}, \bibinfo{person}{David Warde-Farley}, \bibinfo{person}{Sherjil Ozair}, \bibinfo{person}{Aaron Courville}, {and} \bibinfo{person}{Yoshua Bengio}.} \bibinfo{year}{2014}\natexlab{}.
\newblock \showarticletitle{Generative Adversarial Nets}. In \bibinfo{booktitle}{\emph{Advances in Neural Information Processing Systems}}, Vol.~\bibinfo{volume}{27}. \bibinfo{publisher}{Curran Associates, Inc.}, \bibinfo{address}{Red Hook, NY, USA}, \bibinfo{pages}{2672--2680}.
\newblock


\bibitem[Goodman(2005)]%
        {goodman2005fourier}
\bibfield{author}{\bibinfo{person}{Joseph~W. Goodman}.} \bibinfo{year}{2005}\natexlab{}.
\newblock \bibinfo{booktitle}{\emph{Introduction to Fourier Optics} (\bibinfo{edition}{3} ed.)}.
\newblock \bibinfo{publisher}{Roberts and Company Publishers}, \bibinfo{address}{Englewood, CO, USA}.
\newblock


\bibitem[Hen et~al\mbox{.}(2026)]%
        {hen2026diffusion}
\bibfield{author}{\bibinfo{person}{Liav Hen}, \bibinfo{person}{Erez Yosef}, \bibinfo{person}{Dan Raviv}, \bibinfo{person}{Raja Giryes}, {and} \bibinfo{person}{Jacob Scheuer}.} \bibinfo{year}{2026}\natexlab{}.
\newblock \showarticletitle{Inverse design of diffractive metasurfaces using diffusion models}.
\newblock \bibinfo{journal}{\emph{ACS Photonics}} \bibinfo{volume}{13}, \bibinfo{number}{1} (\bibinfo{year}{2026}), \bibinfo{pages}{38--46}.
\newblock
\href{https://doi.org/10.1021/acsphotonics.5c01384}{doi:\nolinkurl{10.1021/acsphotonics.5c01384}}


\bibitem[Ho et~al\mbox{.}(2020)]%
        {ho2020denoising}
\bibfield{author}{\bibinfo{person}{Jonathan Ho}, \bibinfo{person}{Ajay Jain}, {and} \bibinfo{person}{Pieter Abbeel}.} \bibinfo{year}{2020}\natexlab{}.
\newblock \showarticletitle{Denoising Diffusion Probabilistic Models}. In \bibinfo{booktitle}{\emph{Advances in Neural Information Processing Systems}}, Vol.~\bibinfo{volume}{33}. \bibinfo{publisher}{Curran Associates, Inc.}, \bibinfo{address}{Red Hook, NY, USA}, \bibinfo{pages}{6840--6851}.
\newblock


\bibitem[Ho and Salimans(2022)]%
        {ho2022classifier}
\bibfield{author}{\bibinfo{person}{Jonathan Ho} {and} \bibinfo{person}{Tim Salimans}.} \bibinfo{year}{2022}\natexlab{}.
\newblock \bibinfo{title}{Classifier-Free Diffusion Guidance}.
\newblock
\showeprint[arxiv]{2207.12598}~[cs.LG]


\bibitem[Jiang et~al\mbox{.}(2021)]%
        {jiang2021deep}
\bibfield{author}{\bibinfo{person}{Jiaqi Jiang}, \bibinfo{person}{Mingkun Chen}, {and} \bibinfo{person}{Jonathan~A. Fan}.} \bibinfo{year}{2021}\natexlab{}.
\newblock \showarticletitle{Deep neural networks for the evaluation and design of photonic devices}.
\newblock \bibinfo{journal}{\emph{Nature Reviews Materials}}  \bibinfo{volume}{6} (\bibinfo{year}{2021}), \bibinfo{pages}{679--700}.
\newblock
\href{https://doi.org/10.1038/s41578-020-00260-1}{doi:\nolinkurl{10.1038/s41578-020-00260-1}}


\bibitem[Jiang and Fan(2019)]%
        {jiang2019global}
\bibfield{author}{\bibinfo{person}{Jiaqi Jiang} {and} \bibinfo{person}{Jonathan~A. Fan}.} \bibinfo{year}{2019}\natexlab{}.
\newblock \showarticletitle{Global optimization of dielectric metasurfaces using a physics-driven neural network}.
\newblock \bibinfo{journal}{\emph{Nano Letters}} \bibinfo{volume}{19}, \bibinfo{number}{8} (\bibinfo{year}{2019}), \bibinfo{pages}{5366--5372}.
\newblock
\href{https://doi.org/10.1021/acs.nanolett.9b01857}{doi:\nolinkurl{10.1021/acs.nanolett.9b01857}}


\bibitem[Kazanskiy and Khonina(2026)]%
        {kazanskiy2026wavelength}
\bibfield{author}{\bibinfo{person}{Nikolay~L. Kazanskiy} {and} \bibinfo{person}{Svetlana~N. Khonina}.} \bibinfo{year}{2026}\natexlab{}.
\newblock \showarticletitle{Wavelength by design: A comprehensive review of spectral diffractive optical elements}.
\newblock \bibinfo{journal}{\emph{Optics and Lasers in Engineering}}  \bibinfo{volume}{196} (\bibinfo{year}{2026}), \bibinfo{pages}{109374}.
\newblock
\href{https://doi.org/10.1016/j.optlaseng.2025.109374}{doi:\nolinkurl{10.1016/j.optlaseng.2025.109374}}


\bibitem[Kennedy and Eberhart(1995)]%
        {kennedy1995particle}
\bibfield{author}{\bibinfo{person}{James Kennedy} {and} \bibinfo{person}{Russell Eberhart}.} \bibinfo{year}{1995}\natexlab{}.
\newblock \showarticletitle{Particle Swarm Optimization}. In \bibinfo{booktitle}{\emph{Proceedings of ICNN'95---International Conference on Neural Networks}}, Vol.~\bibinfo{volume}{4}. \bibinfo{publisher}{IEEE}, \bibinfo{address}{Piscataway, NJ, USA}, \bibinfo{pages}{1942--1948}.
\newblock
\href{https://doi.org/10.1109/ICNN.1995.488968}{doi:\nolinkurl{10.1109/ICNN.1995.488968}}


\bibitem[Kingma and Welling(2014)]%
        {kingma2014auto}
\bibfield{author}{\bibinfo{person}{Diederik~P. Kingma} {and} \bibinfo{person}{Max Welling}.} \bibinfo{year}{2014}\natexlab{}.
\newblock \bibinfo{title}{Auto-Encoding Variational Bayes}.
\newblock
\shownote{International Conference on Learning Representations}.
\newblock
\showeprint[arxiv]{1312.6114}~[stat.ML]


\bibitem[Lalau-Keraly et~al\mbox{.}(2013)]%
        {lalaukeraly2013adjoint}
\bibfield{author}{\bibinfo{person}{Christopher~M. Lalau-Keraly}, \bibinfo{person}{Samarth Bhargava}, \bibinfo{person}{Owen~D. Miller}, {and} \bibinfo{person}{Eli Yablonovitch}.} \bibinfo{year}{2013}\natexlab{}.
\newblock \showarticletitle{Adjoint Shape Optimization Applied to Electromagnetic Design}.
\newblock \bibinfo{journal}{\emph{Optics Express}} \bibinfo{volume}{21}, \bibinfo{number}{18} (\bibinfo{year}{2013}), \bibinfo{pages}{21693--21701}.
\newblock
\href{https://doi.org/10.1364/OE.21.021693}{doi:\nolinkurl{10.1364/OE.21.021693}}


\bibitem[Lee(1979)]%
        {lee1979binary}
\bibfield{author}{\bibinfo{person}{Wai-Hon Lee}.} \bibinfo{year}{1979}\natexlab{}.
\newblock \showarticletitle{Binary Computer-Generated Holograms}.
\newblock \bibinfo{journal}{\emph{Applied Optics}} \bibinfo{volume}{18}, \bibinfo{number}{21} (\bibinfo{year}{1979}), \bibinfo{pages}{3661--3669}.
\newblock
\href{https://doi.org/10.1364/AO.18.003661}{doi:\nolinkurl{10.1364/AO.18.003661}}


\bibitem[Li et~al\mbox{.}(2023)]%
        {li2023superresolution}
\bibfield{author}{\bibinfo{person}{Wenli Li}, \bibinfo{person}{Pei He}, \bibinfo{person}{Dangyuan Lei}, \bibinfo{person}{Yulong Fan}, \bibinfo{person}{Yangtao Du}, \bibinfo{person}{Bo Gao}, \bibinfo{person}{Zhiqin Chu}, \bibinfo{person}{Longqiu Li}, \bibinfo{person}{Kaipeng Liu}, \bibinfo{person}{Chengxu An}, \bibinfo{person}{Weizheng Yuan}, {and} \bibinfo{person}{Yiting Yu}.} \bibinfo{year}{2023}\natexlab{}.
\newblock \showarticletitle{Super-resolution multicolor fluorescence microscopy enabled by an apochromatic super-oscillatory lens with extended depth-of-focus}.
\newblock \bibinfo{journal}{\emph{Nature Communications}} \bibinfo{volume}{14}, \bibinfo{number}{1} (\bibinfo{year}{2023}), \bibinfo{pages}{5107}.
\newblock
\href{https://doi.org/10.1038/s41467-023-40725-9}{doi:\nolinkurl{10.1038/s41467-023-40725-9}}


\bibitem[Lin et~al\mbox{.}(2018)]%
        {lin2018all}
\bibfield{author}{\bibinfo{person}{Xing Lin}, \bibinfo{person}{Yair Rivenson}, \bibinfo{person}{Nezih~T. Yardimci}, \bibinfo{person}{Muhammed Veli}, \bibinfo{person}{Yi Luo}, \bibinfo{person}{Mona Jarrahi}, {and} \bibinfo{person}{Aydogan Ozcan}.} \bibinfo{year}{2018}\natexlab{}.
\newblock \showarticletitle{All-Optical Machine Learning Using Diffractive Deep Neural Networks}.
\newblock \bibinfo{journal}{\emph{Science}} \bibinfo{volume}{361}, \bibinfo{number}{6406} (\bibinfo{year}{2018}), \bibinfo{pages}{1004--1008}.
\newblock
\href{https://doi.org/10.1126/science.aat8084}{doi:\nolinkurl{10.1126/science.aat8084}}


\bibitem[Liu et~al\mbox{.}(2018a)]%
        {liu2018training}
\bibfield{author}{\bibinfo{person}{Dianjing Liu}, \bibinfo{person}{Yixuan Tan}, \bibinfo{person}{Erfan Khoram}, {and} \bibinfo{person}{Zongfu Yu}.} \bibinfo{year}{2018}\natexlab{a}.
\newblock \showarticletitle{Training deep neural networks for the inverse design of nanophotonic structures}.
\newblock \bibinfo{journal}{\emph{ACS Photonics}} \bibinfo{volume}{5}, \bibinfo{number}{4} (\bibinfo{year}{2018}), \bibinfo{pages}{1365--1369}.
\newblock
\href{https://doi.org/10.1021/acsphotonics.7b01377}{doi:\nolinkurl{10.1021/acsphotonics.7b01377}}


\bibitem[Liu et~al\mbox{.}(2021)]%
        {liu2021tackling}
\bibfield{author}{\bibinfo{person}{Zhaocheng Liu}, \bibinfo{person}{Dayu Zhu}, \bibinfo{person}{Lakshmi Raju}, {and} \bibinfo{person}{Wenshan Cai}.} \bibinfo{year}{2021}\natexlab{}.
\newblock \showarticletitle{Tackling photonic inverse design with machine learning}.
\newblock \bibinfo{journal}{\emph{Advanced Science}} \bibinfo{volume}{8}, \bibinfo{number}{5} (\bibinfo{year}{2021}), \bibinfo{pages}{2002923}.
\newblock
\href{https://doi.org/10.1002/advs.202002923}{doi:\nolinkurl{10.1002/advs.202002923}}


\bibitem[Liu et~al\mbox{.}(2018b)]%
        {liu2018generative}
\bibfield{author}{\bibinfo{person}{Zhaocheng Liu}, \bibinfo{person}{Dayu Zhu}, \bibinfo{person}{Sean~P. Rodrigues}, \bibinfo{person}{Kyu-Tae Lee}, {and} \bibinfo{person}{Wenshan Cai}.} \bibinfo{year}{2018}\natexlab{b}.
\newblock \showarticletitle{Generative model for the inverse design of metasurfaces}.
\newblock \bibinfo{journal}{\emph{Nano Letters}} \bibinfo{volume}{18}, \bibinfo{number}{10} (\bibinfo{year}{2018}), \bibinfo{pages}{6570--6576}.
\newblock
\href{https://doi.org/10.1021/acs.nanolett.8b03171}{doi:\nolinkurl{10.1021/acs.nanolett.8b03171}}


\bibitem[Loshchilov and Hutter(2019)]%
        {loshchilov2019decoupled}
\bibfield{author}{\bibinfo{person}{Ilya Loshchilov} {and} \bibinfo{person}{Frank Hutter}.} \bibinfo{year}{2019}\natexlab{}.
\newblock \bibinfo{title}{Decoupled Weight Decay Regularization}.
\newblock
\shownote{International Conference on Learning Representations}.
\newblock
\showeprint[arxiv]{1711.05101}~[cs.LG]


\bibitem[Ma et~al\mbox{.}(2021)]%
        {ma2021deep}
\bibfield{author}{\bibinfo{person}{Wei Ma}, \bibinfo{person}{Zhaocheng Liu}, \bibinfo{person}{Zhaxylyk~A. Kudyshev}, \bibinfo{person}{Alexandra Boltasseva}, \bibinfo{person}{Wenshan Cai}, {and} \bibinfo{person}{Yongmin Liu}.} \bibinfo{year}{2021}\natexlab{}.
\newblock \showarticletitle{Deep learning for the design of photonic structures}.
\newblock \bibinfo{journal}{\emph{Nature Photonics}} \bibinfo{volume}{15}, \bibinfo{number}{2} (\bibinfo{year}{2021}), \bibinfo{pages}{77--90}.
\newblock
\href{https://doi.org/10.1038/s41566-020-0685-y}{doi:\nolinkurl{10.1038/s41566-020-0685-y}}


\bibitem[Mitchell et~al\mbox{.}(2019)]%
        {mitchell2019model}
\bibfield{author}{\bibinfo{person}{Margaret Mitchell}, \bibinfo{person}{Simone Wu}, \bibinfo{person}{Andrew Zaldivar}, \bibinfo{person}{Parker Barnes}, \bibinfo{person}{Lucy Vasserman}, \bibinfo{person}{Ben Hutchinson}, \bibinfo{person}{Elena Spitzer}, \bibinfo{person}{Inioluwa~Deborah Raji}, {and} \bibinfo{person}{Timnit Gebru}.} \bibinfo{year}{2019}\natexlab{}.
\newblock \showarticletitle{Model Cards for Model Reporting}. In \bibinfo{booktitle}{\emph{Proceedings of the Conference on Fairness, Accountability, and Transparency}}. \bibinfo{publisher}{ACM}, \bibinfo{address}{New York, NY, USA}, \bibinfo{pages}{220--229}.
\newblock
\href{https://doi.org/10.1145/3287560.3287596}{doi:\nolinkurl{10.1145/3287560.3287596}}


\bibitem[Molesky et~al\mbox{.}(2018)]%
        {molesky2018inverse}
\bibfield{author}{\bibinfo{person}{Sean Molesky}, \bibinfo{person}{Zin Lin}, \bibinfo{person}{Alexander~Y. Piggott}, \bibinfo{person}{Weiliang Jin}, \bibinfo{person}{Jelena Vuckovic}, {and} \bibinfo{person}{Alejandro~W. Rodriguez}.} \bibinfo{year}{2018}\natexlab{}.
\newblock \showarticletitle{Inverse Design in Nanophotonics}.
\newblock \bibinfo{journal}{\emph{Nature Photonics}} \bibinfo{volume}{12}, \bibinfo{number}{11} (\bibinfo{year}{2018}), \bibinfo{pages}{659--670}.
\newblock
\href{https://doi.org/10.1038/s41566-018-0246-9}{doi:\nolinkurl{10.1038/s41566-018-0246-9}}


\bibitem[Mondal et~al\mbox{.}(2026)]%
        {mondal2026mxdiffusion}
\bibfield{author}{\bibinfo{person}{Sujoy Mondal}, \bibinfo{person}{Taehyuk Park}, \bibinfo{person}{Sudipta Biswas}, \bibinfo{person}{Alan~X. Wang}, {and} \bibinfo{person}{Wenshan Cai}.} \bibinfo{year}{2026}\natexlab{}.
\newblock \showarticletitle{{MxDiffusion}: a physics-aware Maxwell's-law-guided diffusion model strategy for inverse photonic metasurface design}.
\newblock \bibinfo{journal}{\emph{Nano Letters}} \bibinfo{volume}{26}, \bibinfo{number}{14} (\bibinfo{year}{2026}), \bibinfo{pages}{4897--4905}.
\newblock
\href{https://doi.org/10.1021/acs.nanolett.6c00943}{doi:\nolinkurl{10.1021/acs.nanolett.6c00943}}


\bibitem[Paullada et~al\mbox{.}(2021)]%
        {paullada2021data}
\bibfield{author}{\bibinfo{person}{Amandalynne Paullada}, \bibinfo{person}{Inioluwa~Deborah Raji}, \bibinfo{person}{Emily~M. Bender}, \bibinfo{person}{Emily Denton}, {and} \bibinfo{person}{Alex Hanna}.} \bibinfo{year}{2021}\natexlab{}.
\newblock \showarticletitle{Data and Its (Dis)contents: A Survey of Dataset Development and Use in Machine Learning Research}.
\newblock \bibinfo{journal}{\emph{Patterns}} \bibinfo{volume}{2}, \bibinfo{number}{11} (\bibinfo{year}{2021}), \bibinfo{pages}{100336}.
\newblock
\href{https://doi.org/10.1016/j.patter.2021.100336}{doi:\nolinkurl{10.1016/j.patter.2021.100336}}


\bibitem[Piggott et~al\mbox{.}(2015)]%
        {piggott2015inverse}
\bibfield{author}{\bibinfo{person}{Alexander~Y. Piggott}, \bibinfo{person}{Jesse Lu}, \bibinfo{person}{Konstantinos~G. Lagoudakis}, \bibinfo{person}{Jan Petykiewicz}, \bibinfo{person}{Thomas~M. Babinec}, {and} \bibinfo{person}{Jelena Vuckovic}.} \bibinfo{year}{2015}\natexlab{}.
\newblock \showarticletitle{Inverse Design and Demonstration of a Compact and Broadband On-Chip Wavelength Demultiplexer}.
\newblock \bibinfo{journal}{\emph{Nature Photonics}} \bibinfo{volume}{9}, \bibinfo{number}{6} (\bibinfo{year}{2015}), \bibinfo{pages}{374--377}.
\newblock
\href{https://doi.org/10.1038/nphoton.2015.69}{doi:\nolinkurl{10.1038/nphoton.2015.69}}


\bibitem[Rogers et~al\mbox{.}(2012)]%
        {rogers2012superoscillatory}
\bibfield{author}{\bibinfo{person}{Edward T.~F. Rogers}, \bibinfo{person}{Jari Lindberg}, \bibinfo{person}{Tapashree Roy}, \bibinfo{person}{Salvatore Savo}, \bibinfo{person}{Jennifer~E. Chad}, \bibinfo{person}{Mark~R. Dennis}, {and} \bibinfo{person}{Nikolay~I. Zheludev}.} \bibinfo{year}{2012}\natexlab{}.
\newblock \showarticletitle{A super-oscillatory lens optical microscope for subwavelength imaging}.
\newblock \bibinfo{journal}{\emph{Nature Materials}} \bibinfo{volume}{11}, \bibinfo{number}{5} (\bibinfo{year}{2012}), \bibinfo{pages}{432--435}.
\newblock
\href{https://doi.org/10.1038/nmat3280}{doi:\nolinkurl{10.1038/nmat3280}}


\bibitem[Seldowitz et~al\mbox{.}(1987)]%
        {seldowitz1987synthesis}
\bibfield{author}{\bibinfo{person}{Michael~A. Seldowitz}, \bibinfo{person}{Jan~P. Allebach}, {and} \bibinfo{person}{Donald~W. Sweeney}.} \bibinfo{year}{1987}\natexlab{}.
\newblock \showarticletitle{Synthesis of Digital Holograms by Direct Binary Search}.
\newblock \bibinfo{journal}{\emph{Applied Optics}} \bibinfo{volume}{26}, \bibinfo{number}{14} (\bibinfo{year}{1987}), \bibinfo{pages}{2788--2798}.
\newblock
\href{https://doi.org/10.1364/AO.26.002788}{doi:\nolinkurl{10.1364/AO.26.002788}}


\bibitem[Shahriari et~al\mbox{.}(2016)]%
        {shahriari2016taking}
\bibfield{author}{\bibinfo{person}{Bobak Shahriari}, \bibinfo{person}{Kevin Swersky}, \bibinfo{person}{Ziyu Wang}, \bibinfo{person}{Ryan~P. Adams}, {and} \bibinfo{person}{Nando de Freitas}.} \bibinfo{year}{2016}\natexlab{}.
\newblock \showarticletitle{Taking the Human Out of the Loop: A Review of Bayesian Optimization}.
\newblock \bibinfo{journal}{\emph{Proc. IEEE}} \bibinfo{volume}{104}, \bibinfo{number}{1} (\bibinfo{year}{2016}), \bibinfo{pages}{148--175}.
\newblock
\href{https://doi.org/10.1109/JPROC.2015.2494218}{doi:\nolinkurl{10.1109/JPROC.2015.2494218}}


\bibitem[Snoek et~al\mbox{.}(2012)]%
        {snoek2012practical}
\bibfield{author}{\bibinfo{person}{Jasper Snoek}, \bibinfo{person}{Hugo Larochelle}, {and} \bibinfo{person}{Ryan~P. Adams}.} \bibinfo{year}{2012}\natexlab{}.
\newblock \showarticletitle{Practical Bayesian Optimization of Machine Learning Algorithms}. In \bibinfo{booktitle}{\emph{Advances in Neural Information Processing Systems}}, Vol.~\bibinfo{volume}{25}. \bibinfo{publisher}{Curran Associates, Inc.}, \bibinfo{address}{Red Hook, NY, USA}, \bibinfo{pages}{2951--2959}.
\newblock


\bibitem[Su et~al\mbox{.}(2018)]%
        {su2018fully}
\bibfield{author}{\bibinfo{person}{Logan Su}, \bibinfo{person}{Rahul Trivedi}, \bibinfo{person}{Neil~V. Sapra}, \bibinfo{person}{Alexander~Y. Piggott}, \bibinfo{person}{Dries Vercruysse}, {and} \bibinfo{person}{Jelena Vuckovic}.} \bibinfo{year}{2018}\natexlab{}.
\newblock \showarticletitle{Fully-Automated Optimization of Grating Couplers}.
\newblock \bibinfo{journal}{\emph{Optics Express}} \bibinfo{volume}{26}, \bibinfo{number}{4} (\bibinfo{year}{2018}), \bibinfo{pages}{4023--4034}.
\newblock
\href{https://doi.org/10.1364/OE.26.004023}{doi:\nolinkurl{10.1364/OE.26.004023}}


\bibitem[Takamoto et~al\mbox{.}(2022)]%
        {takamoto2022pdebench}
\bibfield{author}{\bibinfo{person}{Makoto Takamoto}, \bibinfo{person}{Timothy Praditia}, \bibinfo{person}{Raphael Leiteritz}, \bibinfo{person}{Dan MacKinlay}, \bibinfo{person}{Francesco Alesiani}, \bibinfo{person}{Dirk Pfl{\"u}ger}, {and} \bibinfo{person}{Mathias Niepert}.} \bibinfo{year}{2022}\natexlab{}.
\newblock \showarticletitle{{PDEBench}: An Extensive Benchmark for Scientific Machine Learning}. In \bibinfo{booktitle}{\emph{Advances in Neural Information Processing Systems}}, Vol.~\bibinfo{volume}{35}. \bibinfo{publisher}{Curran Associates, Inc.}, \bibinfo{address}{Red Hook, NY, USA}, \bibinfo{pages}{1596--1611}.
\newblock


\bibitem[Toraldo~di Francia(1955)]%
        {toraldo1955resolving}
\bibfield{author}{\bibinfo{person}{Giuliano Toraldo~di Francia}.} \bibinfo{year}{1955}\natexlab{}.
\newblock \showarticletitle{Resolving Power and Information}.
\newblock \bibinfo{journal}{\emph{Journal of the Optical Society of America}} \bibinfo{volume}{45}, \bibinfo{number}{7} (\bibinfo{year}{1955}), \bibinfo{pages}{497--501}.
\newblock
\href{https://doi.org/10.1364/JOSA.45.000497}{doi:\nolinkurl{10.1364/JOSA.45.000497}}


\bibitem[Trabucco et~al\mbox{.}(2022)]%
        {trabucco2022design}
\bibfield{author}{\bibinfo{person}{Brandon Trabucco}, \bibinfo{person}{Xinyang Geng}, \bibinfo{person}{Aviral Kumar}, {and} \bibinfo{person}{Sergey Levine}.} \bibinfo{year}{2022}\natexlab{}.
\newblock \showarticletitle{{Design-Bench}: Benchmarks for Data-Driven Offline Model-Based Optimization}. In \bibinfo{booktitle}{\emph{Proceedings of the 39th International Conference on Machine Learning}} \emph{(\bibinfo{series}{Proceedings of Machine Learning Research}, Vol.~\bibinfo{volume}{162})}. \bibinfo{publisher}{PMLR}, \bibinfo{address}{Baltimore, MD, USA}, \bibinfo{pages}{21658--21676}.
\newblock


\bibitem[Wiecha et~al\mbox{.}(2021)]%
        {wiecha2021deep}
\bibfield{author}{\bibinfo{person}{Peter~R. Wiecha}, \bibinfo{person}{Arnaud Arbouet}, \bibinfo{person}{Christian Girard}, {and} \bibinfo{person}{Otto~L. Muskens}.} \bibinfo{year}{2021}\natexlab{}.
\newblock \showarticletitle{Deep learning in nano-photonics: inverse design and beyond}.
\newblock \bibinfo{journal}{\emph{Photonics Research}} \bibinfo{volume}{9}, \bibinfo{number}{5} (\bibinfo{year}{2021}), \bibinfo{pages}{B182--B200}.
\newblock
\href{https://doi.org/10.1364/PRJ.415960}{doi:\nolinkurl{10.1364/PRJ.415960}}


\bibitem[Wilkinson et~al\mbox{.}(2016)]%
        {wilkinson2016fair}
\bibfield{author}{\bibinfo{person}{Mark~D. Wilkinson} {et~al\mbox{.}}} \bibinfo{year}{2016}\natexlab{}.
\newblock \showarticletitle{The {FAIR} Guiding Principles for Scientific Data Management and Stewardship}.
\newblock \bibinfo{journal}{\emph{Scientific Data}}  \bibinfo{volume}{3} (\bibinfo{year}{2016}), \bibinfo{pages}{160018}.
\newblock
\href{https://doi.org/10.1038/sdata.2016.18}{doi:\nolinkurl{10.1038/sdata.2016.18}}


\bibitem[Yuan et~al\mbox{.}(2014)]%
        {yuan2014planar}
\bibfield{author}{\bibinfo{person}{Guanghui Yuan}, \bibinfo{person}{Edward T.~F. Rogers}, \bibinfo{person}{Tapashree Roy}, \bibinfo{person}{Giorgio Adamo}, \bibinfo{person}{Zexiang Shen}, {and} \bibinfo{person}{Nikolay~I. Zheludev}.} \bibinfo{year}{2014}\natexlab{}.
\newblock \showarticletitle{Planar super-oscillatory lens for sub-diffraction optical needles at violet wavelengths}.
\newblock \bibinfo{journal}{\emph{Scientific Reports}}  \bibinfo{volume}{4} (\bibinfo{year}{2014}), \bibinfo{pages}{6333}.
\newblock
\href{https://doi.org/10.1038/srep06333}{doi:\nolinkurl{10.1038/srep06333}}


\bibitem[Zhang et~al\mbox{.}(2023)]%
        {zhang2023diffusion}
\bibfield{author}{\bibinfo{person}{Zezhou Zhang}, \bibinfo{person}{Chuanchuan Yang}, \bibinfo{person}{Yifeng Qin}, \bibinfo{person}{Hao Feng}, \bibinfo{person}{Jiqiang Feng}, {and} \bibinfo{person}{Hongbin Li}.} \bibinfo{year}{2023}\natexlab{}.
\newblock \showarticletitle{Diffusion probabilistic model based accurate and high-degree-of-freedom metasurface inverse design}.
\newblock \bibinfo{journal}{\emph{Nanophotonics}} \bibinfo{volume}{12}, \bibinfo{number}{20} (\bibinfo{year}{2023}), \bibinfo{pages}{3871--3881}.
\newblock
\href{https://doi.org/10.1515/nanoph-2023-0292}{doi:\nolinkurl{10.1515/nanoph-2023-0292}}


\end{thebibliography}
